\documentclass[12pt]{article}
\usepackage[margin=1.8cm]{geometry}
\usepackage{graphicx}
\usepackage{cite}
\usepackage{amsmath}
\usepackage{mathtools}
\usepackage{amssymb}
\newcommand{\mysection}{\setcounter{equation}{0}\section}

\def\beq{\begin{equation}}
\def\eeq{\end{equation}}
\def\beqa{\begin{eqnarray}}
\def\eeqa{\end{eqnarray}}
 
\begin{document}

\begin{center}
{\Large \bf Four-loop cusp anomalous dimension in massive QCD}
\end{center}

\vspace{2mm}

\begin{center}
{\large Nikolaos Kidonakis}\\

\vspace{2mm}

{\it Department of Physics, Kennesaw State University, \\
Kennesaw, GA 30144, USA}

\end{center}

\begin{abstract}
I present the complete exact result for the QCD cusp anomalous dimension with massive quarks at four loops. The result is written in terms of a large number of multiple polylogarithms of weight up to seven, and it involves nine distinct color structures. Previously known results for three of these color structures and conjectured results for two more of them are confirmed, and new results for the remaining four color structures are derived. In addition, I revisit previous approximate results at all loop orders that are derived from the asymptotics of the cusp anomalous dimension at small and large quark velocities. Detailed comparisons at two, three, and four loops between exact results and approximate results fully validate the approximation method and show its extraordinary accuracy over all values of quark velocities. I also provide two alternative approximations at four loops that take into account some additional simple terms, and I show that all these four-loop approximations are excellent and practically indistinguishable numerically.
\end{abstract}

\mysection{Introduction}

The QCD cusp anomalous dimension \cite{AMP,BNS,KnSc,IKR,KRsj,KR1,KR2,GPK,KR3,KMM,AGhq,NK2loop,NK2lp,NKtW,CHMS,GHKM1,GHKM2,NK3loopcusp,GHS,AGG1,BGHS,NK3loop,BDHY,GLP,AGG2,NK4loop,NKichep26} is the simplest kind of soft anomalous dimensions, which control the infrared behavior of QCD scattering amplitudes. Thus, it is an essential ingredient in all calculations of soft anomalous dimensions for processes with nontrivial color structures, see e.g. Refs. \cite{NKGS1,NKGS2,NK03,NKsch,NKtt2l,NKtch,FK2020,NKsch25}, and Refs. \cite{NKrev99,NKrev04,NKrev18,NKuni} for reviews.

In the eikonal approximation, the radiation of soft gluons by partons (i.e. quarks or gluons) is described via the use of Wilson  lines. The partons are represented by ordered exponentials in which the path is a straight line in the direction of the parton four-velocity $v$ as
\beq                                                   
W({\lambda}_2,{\lambda}_1;x)=
P\exp\left(-ig\int_{{\lambda}_1}^{{\lambda}_2}d{\lambda}\; 
v{\cdot} A ({\lambda}v+x)\right)\, ,
\label{Wl}
\eeq
where $P$ orders group products in the same sense as the integration variable $\lambda$, and $A$ is the gauge field. 
A cusp is formed by two eikonal lines meeting at a color singlet vertex. This vertex is associated with ultraviolet divergences which require renormalization. The cusp anomalous dimension is the anomalous dimension in the associated renormalization group equation.

The massive cusp anomalous dimension, $\Gamma_{\rm cusp}$, where the Wilson lines represent quarks with nonzero mass, has a complicated structure at higher orders. At one loop it is given simply in terms of logarithms, but at two loops it involves polylogarithms, and at three loops it employs harmonic polylogarithms that involve the masses of these particles \cite{NK2loop,NK2lp,GHKM1,GHKM2,NK3loopcusp}. Until now,  $\Gamma_{\rm cusp}$ was known fully only through three loops, with some terms as well as limits for small and large cusp angles also known at four loops. In Ref. \cite{NK4loop}, an approximation was proposed that uses the asymptotic behavior of the cusp anomalous dimension at small and large velocities to construct an approximate formula that can be used for all values of the velocity. 

In this paper, the complete and exact four-loop result is calculated and expressed in terms of multiple polylogarithms of weight up to seven. The result is written as a sum over nine distinct color structures. The simplest three of those have been known for some time, and there have been conjectures for two more. We rederive the three known results, confirm the conjectures for the other two, and provide complete results for the last four of the color structures which involve, by far, the most complicated expressions.

Furthermore, we construct two additional approximations at four loops that involve the previously conjectured terms and some additional terms at small quark velocities.
A detailed numerical comparison shows superb agreement between all approximate formulas and the exact results at two, three, and four loops. The comparisons extend the previous study of the approximate results and they fully validate the approximation method of Ref. \cite{NK4loop}. 

We consider eikonal lines representing quarks with mass $m$, four-velocities $v_i$, and momenta $p_i^{\mu}=({\sqrt s}/2) v_i^{\mu}$, with $i=1,2$, where $s=(p_1+p_2)^2$. Then, the quark speed is $\beta=\sqrt{1-4m^2/s}$. The possible values of $\beta$ range from a minimum of 0 at absolute threshold, where $s=4m^2$, to an upper limit of 1 (the value of 1 is for $m=0$). The relation of the speed $\beta$ to the cusp angle $\theta=\cosh^{-1}(v_1 \cdot v_2/\sqrt{v_1^2 v_2^2})$ is $\beta=\tanh(\theta/2)$. 

The perturbative series for the QCD cusp anomalous dimension is 
\beq
\Gamma_{\rm cusp}=\sum_{n=1}^{\infty} \left(\frac{\alpha_s}{\pi}\right)^n \Gamma^{(n)}
\eeq 
where $\alpha_s$ is the strong coupling. At two loops and higher, the expressions involve explicitly the number of light-quark flavors, $n_f$. We note that while the results may be expressed either in terms of $\beta$ or $\theta$, and are also applicable to cases with different masses for the two eikonal lines, in the numerical results in this paper we will plot the cusp anomalous dimension as a function of $\beta$, the quark speed.

In Section 2, we review results for the massive cusp anomalous dimension at one, two, and three loops. In Section 3, we present the new results at four loops in compact form, leaving the detailed expressions for Appendix C. In Section 4, we briefly discuss the small-$\beta$ and large-$\beta$ expansions of $\Gamma^{(n)}$ through four loops. In Section 5, we revisit the approximation method of Ref. \cite{NK4loop} and we derive two alternative expressions at four loops. In Section 6, we study in detail the numerical comparison of the exact and approximate expressions at two, three, and four loops for $n_f=3$, $n_f=4$, and $n_f=5$. We conclude in Section 7. Appendix A has various expressions and definitions for the light-like (massless) cusp anomalous dimension, while Appendix B has results for the small-$\beta$ expansion of the massive cusp anomalous dimension at four loops. Appendix C has the detailed expressions for the four-loop massive cusp anomalous dimension in terms of multiple polylogarithms.

\mysection{Massive cusp anomalous dimension through three loops}

We begin with an overview of results for the massive cusp anomalous dimension in QCD at one, two, and three loops. We refer to Appendix A for definitions of the various constants appearing in the equations throughout the text.

The QCD cusp anomalous dimension at one loop is given by
\beq
\Gamma^{(1)}=-C_F \left[\frac{(1+\beta^2)}{2\beta}\ln\left(\frac{1-\beta}{1+\beta}\right) +1 \right] \, .
\label{cusp1loop}
\eeq 

This one-loop result can also be expressed in terms of the cusp angle, $\theta$, as
\beq
\Gamma^{(1)}=C_F (\theta \coth\theta -1) \, .
\label{cusp1looptheta}
\eeq 

The fully analytical result for the two-loop massive cusp anomalous dimension in QCD was given in \cite{NK2loop,NK2lp,NKtW}:
\beqa
\Gamma^{(2)}&=&K_2 \, \Gamma^{(1)}+C_F C_A \left\{\frac{1}{2}+\frac{\zeta_2}{2}
+\frac{1}{2}\ln^2\left(\frac{1-\beta}{1+\beta}\right) \right. 
\nonumber \\ && \hspace{21mm} 
{}+\frac{(1+\beta^2)}{4\beta}\left[\zeta_2\ln\left(\frac{1-\beta}{1+\beta}\right)-\ln^2\left(\frac{1-\beta}{1+\beta}\right) +\frac{1}{3}\ln^3\left(\frac{1-\beta}{1+\beta}\right)
-{\rm Li}_2\left(\frac{4\beta}{(1+\beta)^2}\right)\right] 
\nonumber \\ && \hspace{21mm} 
{}+\frac{(1+\beta^2)^2}{8\beta^2}\left[-\zeta_3-\zeta_2\ln\left(\frac{1-\beta}{1+\beta}\right)-\frac{1}{3}\ln^3\left(\frac{1-\beta}{1+\beta}\right) \right. 
\nonumber \\ && \hspace{45mm} \left. \left.
{}-\ln\left(\frac{1-\beta}{1+\beta}\right) {\rm Li}_2\left(\frac{(1-\beta)^2}{(1+\beta)^2}\right)
+{\rm Li}_3\left(\frac{(1-\beta)^2}{(1+\beta)^2}\right)\right] \right\}
\label{cusp2loop}
\eeqa
where $K_2$ \cite{KT82} is given in Eq. (\ref{K2}) of Appendix A.

In terms of $\theta$, this two-loop result is given by
\beqa
\Gamma^{(2)}&=&K_2 \, \Gamma^{(1)}+C_F C_A \left\{\frac{1}{2}+\frac{\zeta_2}{2}+\frac{\theta^2}{2} 
-\frac{1}{2}\coth\theta\left[\zeta_2\theta+\theta^2
+\frac{\theta^3}{3}+{\rm Li}_2\left(1-e^{-2\theta}\right)\right] \right.
\nonumber \\ && \hspace{31mm} \left.
{}+\frac{1}{2}\coth^2\theta\left[-\zeta_3+\zeta_2\theta+\frac{\theta^3}{3}
+\theta \, {\rm Li}_2\left(e^{-2\theta}\right)
+{\rm Li}_3\left(e^{-2\theta}\right)\right] \right\}\, .
\label{cusp2looptheta}
\eeqa

The QCD cusp anomalous dimension at three loops was calculated in Refs. \cite{GHKM1,GHKM2}. The result was expressed in terms of a number of harmonic polylogarithms of up to weight 5. The result from \cite{GHKM1,GHKM2} was later reexpressed in terms of regular polylogarithms and single integrals of them in Ref. \cite{NK3loopcusp}. The three-loop cusp anomalous dimension can be written as
\beq
\Gamma^{(3)}= K_3 \, \Gamma^{(1)}
+2 K_2 \left(\Gamma^{(2)}-K_2 \, \Gamma^{(1)}\right)+C^{(3)} \, ,
\label{cusp3loop}
\eeq
where $K_3$ \cite{MVV04} is given in Eq. (\ref{K3}) of Appendix A,
and $C^{(3)}$ has a long expression which can be found in Ref. \cite{NK4loop}.

\mysection{Massive cusp anomalous dimension at four loops}

\begin{figure}[h!]
\begin{center}
\includegraphics[width=85mm]{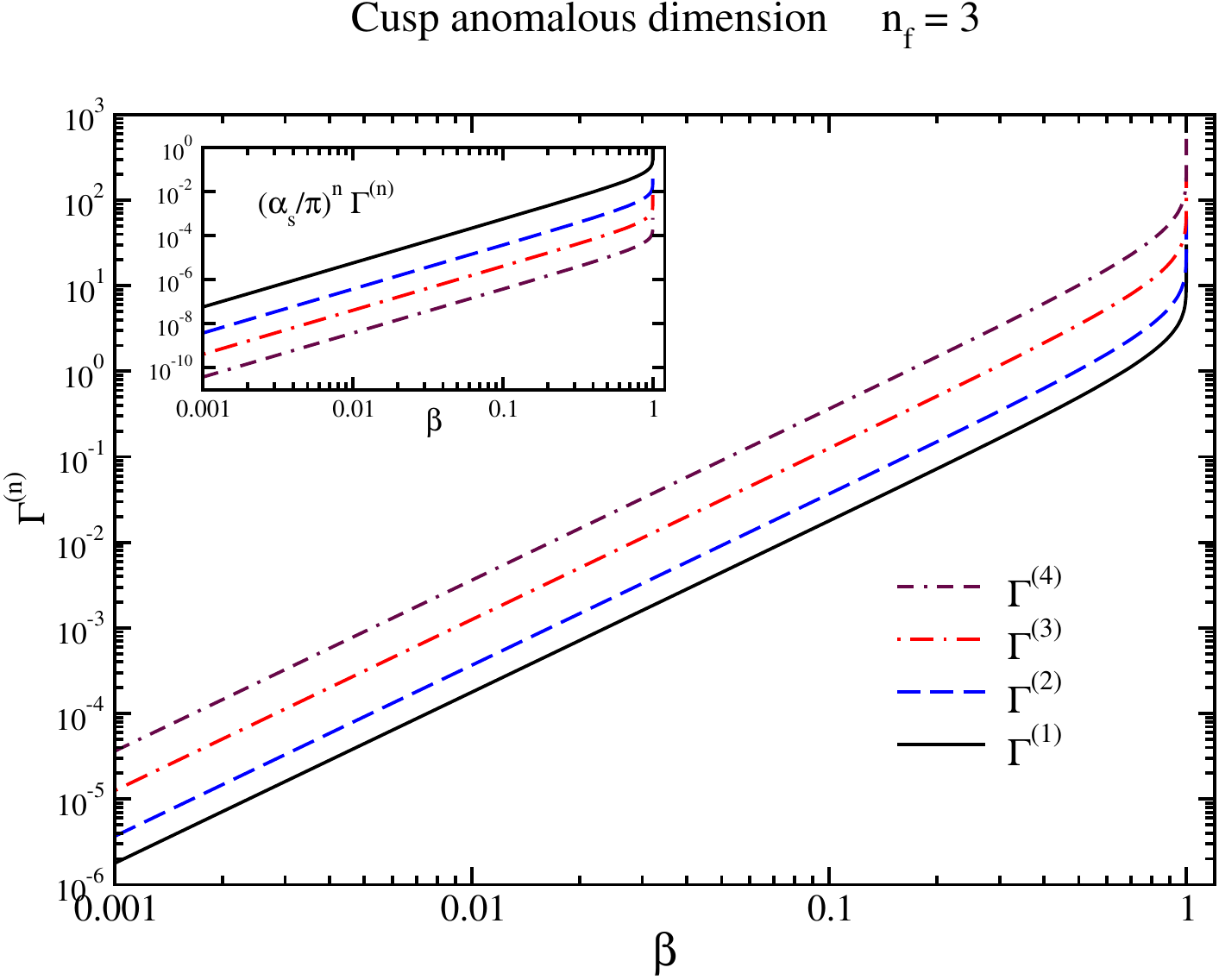}
\hspace{5mm}
\includegraphics[width=85mm]{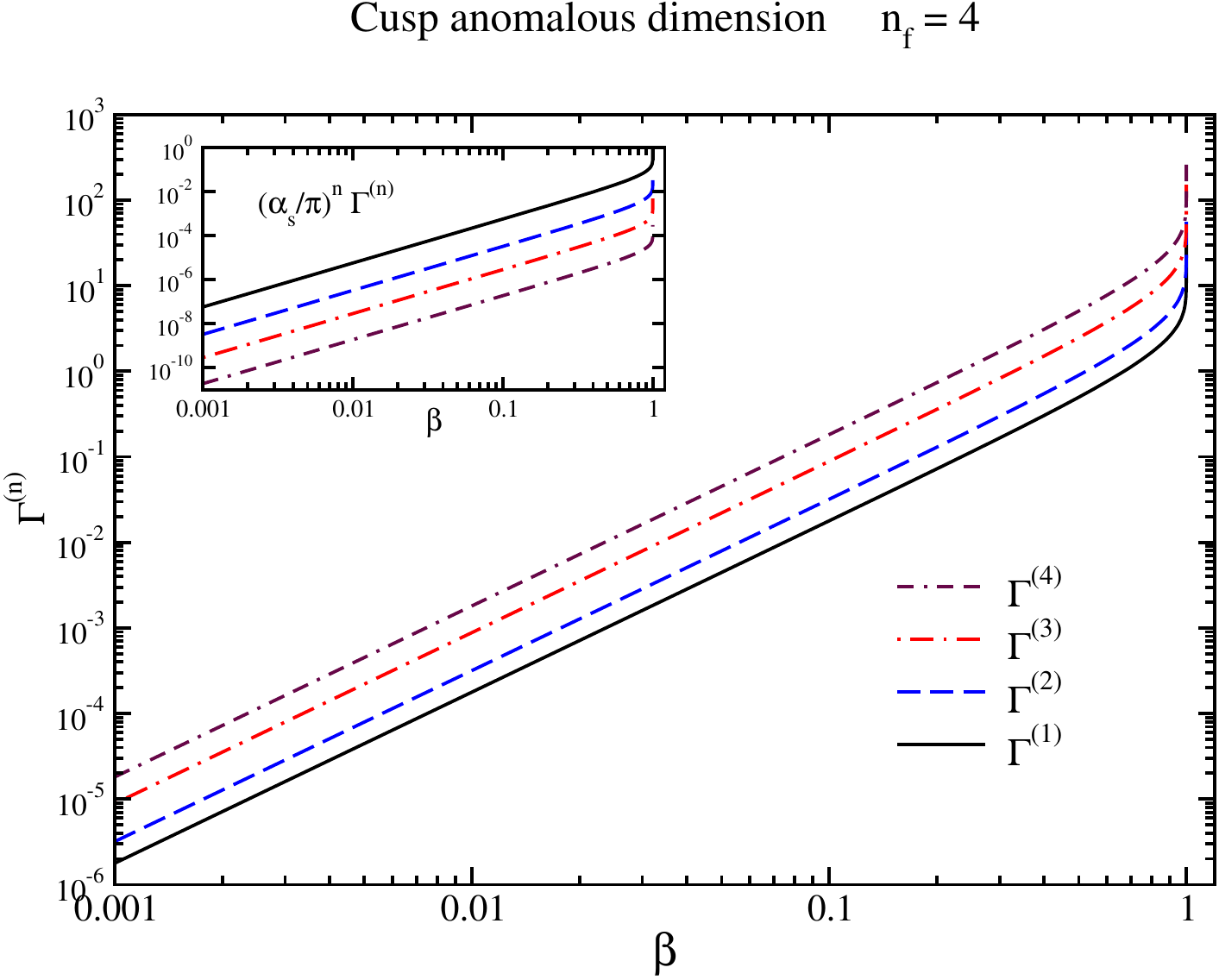}
\\ \vspace{3mm}
\includegraphics[width=85mm]{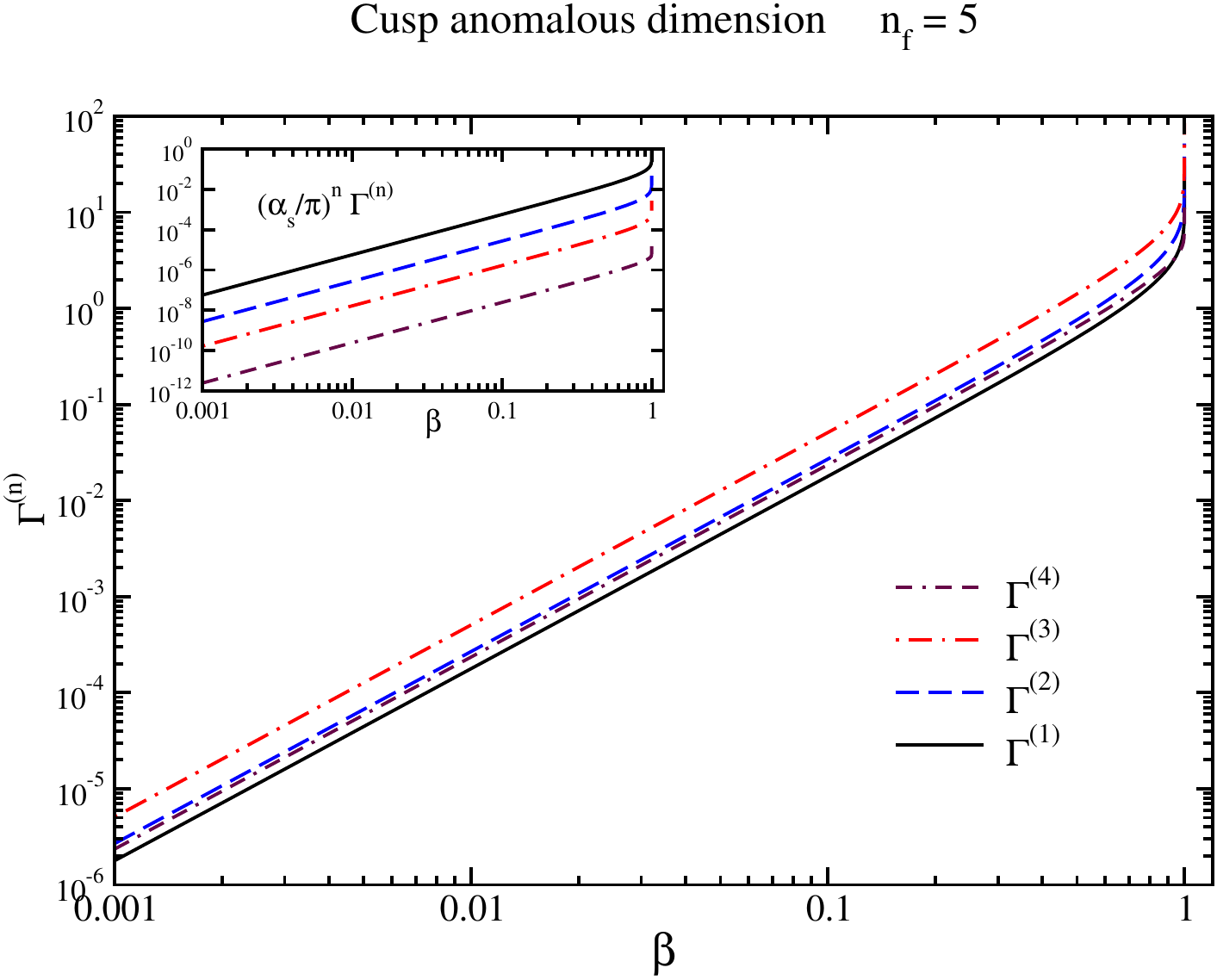}
\hspace{5mm}
\includegraphics[width=85mm]{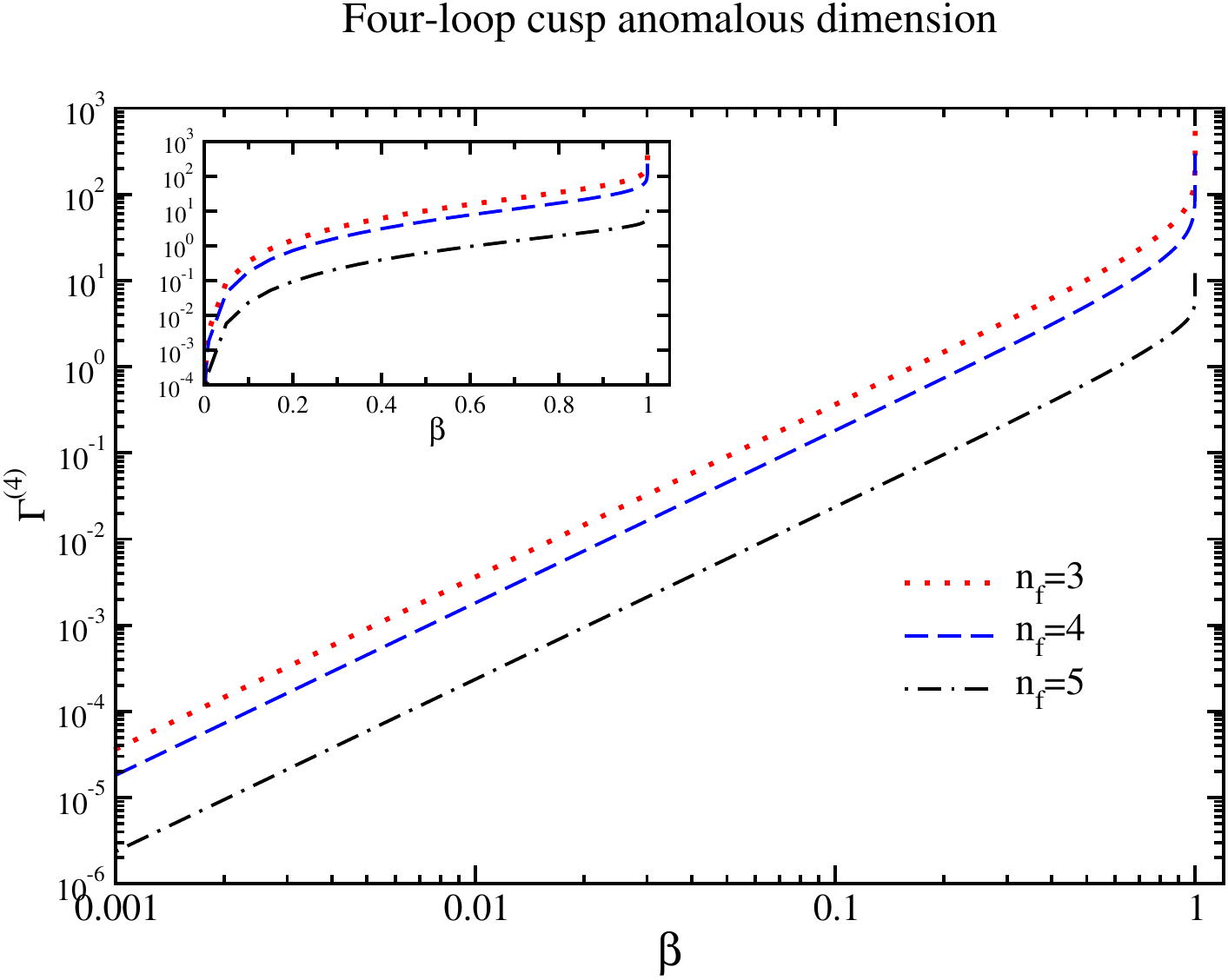}
\caption{The cusp anomalous dimension at one, two, three, and four loops for $n_f=3$ (upper left), $n_f=4$ (upper right), and $n_f=5$ (lower left) (the inset plots use $\alpha_s=0.1$). The four-loop results for the three $n_f$ values are compared in the lower right plot.} 
\label{gammacusp}
\end{center}
\end{figure}

The four-loop massive QCD cusp anomalous dimension can be written as a sum of terms over the nine distinct color structures:
\beqa
\Gamma^{(4)}&=&\Gamma^{(4)\, C_F C_A^3}+\Gamma^{(4)\, C_F^3 n_f}
+\Gamma^{(4)\, C_F^2 C_A n_f}+\Gamma^{(4)\, C_F C_A^2 n_f}+\Gamma^{(4)\, C_F^2 n_f^2} 
+\Gamma^{(4)\, C_F C_A n_f^2} +\Gamma^{(4)\, C_F n_f^3} 
\nonumber \\ &&
{}+\Gamma^{(4)\, d_F d_F n_f}+\Gamma^{(4)\, d_F d_A} \, .
\label{Gamma4}
\eeqa
The results involve a very large number of multiple polylogarithms of weight up to seven, and they were derived with the assistance of OpenAI's GPT-6.3 Astra \cite{OpenAI}.

However, the results for five of the color structures in the above expression are relatively simple.
Three of the terms were already known, and they are given simply by $\Gamma^{(1)}$ times the terms of the corresponding color factor of the four-loop lightlike cusp anomalous dimension $K_4$ (see Appendix A for all relevant expressions). Thus, we have
\beq
\Gamma^{(4)\, C_F^3 n_f}= K_4^{C_F^2 n_f}  \, \Gamma^{(1)}\, ,  \qquad
\Gamma^{(4)\, C_F^2 n_f^2}= K_4^{C_F n_f^2}  \, \Gamma^{(1)}\, , \qquad
\Gamma^{(4)\, C_F n_f^3}=K_4^{n_f^3} \, \Gamma^{(1)} \, ,
\eeq
where the color factors are givens in Eqs. (\ref{K4CF2nf}), (\ref{K4CFnf2}), and (\ref{K4nf3}).

The $C_F^2 C_A n_f$ and $C_F C_A n_f^2$ terms were conjectured in Refs. \cite{GHKM1,GHKM2,AGG2} and have now been verified by the complete calculation. The $C_F^2 C_A n_f$ terms are
\beq
\Gamma^{(4) \, C_F^2 C_A n_f}=2 K_3^{C_F n_f} (\Gamma^{(2)}-K_2 \Gamma^{(1)})+K_4^{C_F C_A n_f} \, \Gamma^{(1)}
\label{cf2canf}
\eeq
while the $C_F C_A n_f^2$ terms are  
\beq
\Gamma^{(4) \, C_F C_A n_f^2}=\frac{19}{81} n_f^2 T_F^2 (\Gamma^{(2)}-K_2 \Gamma^{(1)})+K_4^{C_A n_f^2} \, \Gamma^{(1)}
\label{cfcanf2}
\eeq
where the color factors are given in Eqs. (\ref{K3CFnf}), (\ref{K4CFCAnf}), and (\ref{K4CAnf2}). Both of these expressions are also consistent with the small-$\beta$ expansions in Eqs. (\ref{4lb2}) and (\ref{4lb4}) of Appendix B. 

The remaining four of the terms in Eq. (\ref{Gamma4}) were not known (or conjectured) until now, and they have very complicated and long expressions. These four terms may be written via the following compact expressions
\beq 
\Gamma^{(4)\, C_F C_A^3}= C_F C_A^3 \left( 2 \, P - \frac{Q}{3}\right) \, ,
\eeq
\beq
\Gamma^{(4) \, d_F d_A }= 8  \frac{d_F d_A}{N_c} \, Q \, ,
\eeq
\beq
\Gamma^{(4) \, d_F d_F n_f}= \frac{d_F d_F n_f}{3N_c}  \,  \left(16 \, B-\frac{\Gamma^{(4)\, C_F^3 n_f}}{C_F^3 n_f T_F} \right) \, ,
\eeq
\beq
\Gamma^{(4)\, C_F C_A^2 n_f}=4C_F C_A^2 n_f T_F\, M - \frac{C_A}{2C_F} \Gamma^{(4) \, C_F^2 C_A n_f} 
-\frac{C_A^2}{4C_F^2} \Gamma^{(4) \, C_F^3 n_f}  -\frac{C_F C_A^3 T_F}{24 d_F d_F} \Gamma^{(4) \, d_F d_F n_f} \, ,
\eeq
where the formulas for $P$, $Q$, $M$, and $B$ involve large numbers of multiple polylogarithms of weight up to seven, and they are given explicitly in Appendix C.

The complete result for the four-loop massive QCD cusp anomalous dimension agrees with all previous known and conjectured analytical results as well as the small-$\beta$ expansions and the large-$\beta$ limits. 

In Fig. \ref{gammacusp}, we plot the cusp anomalous dimension for $n_f=3$, $n_f=4$, and $n_f=5$. Exact results are shown at one, two, three, and four loops. The one-loop result is independent of the number of flavors and, thus, it is the same in all four plots. We note that all results shown are positive. We also remind the reader that all results are infinite at $\beta=1$. The highest value of $\beta$ for which numerical results have been derived in this study is $\beta=0.9999999999$. It can be seen that for $n_f=3$ and $n_f=4$, the numerical values of $\Gamma^{(n)}$ increase with the perturbative order, and this is also the case (except at four loops) for $n_f=5$. However, when multiplied by $(\alpha_s/\pi)^n$, one observes a reversal of the relative values, as shown in three inset plots, indicating good perturbative convergence.

\mysection{Small-$\beta$ and large-$\beta$ behavior of $\Gamma_{\rm cusp}$ through four loops}

For small $\beta$, we can expand the cusp anomalous dimension around $\beta=0$ as
\beq
\Gamma^{(n)}=\sum_{k=1}^{\infty} \Gamma^{(n)}_{\beta^{2k}} \, .
\eeq
At one, two, and three loops, the derivation of the small-$\beta$ expansion is straightforward and has been known for a long time. 
The small-$\beta$ expansion at four loops was presented in \cite{NK4loop} based on the small-$\theta$ expansion derived in \cite{GLP}. The detailed expressions are given in Appendix B.

The massless limit, $m \to 0$, of the cusp anomalous dimension, which is the large-$\beta$ limit ($\beta \to 1$),
is given by
\beq
\lim_{\beta \to 1} \Gamma^{(n)}= K_n  \lim_{\beta \to 1} \Gamma^{(1)}+ P_n 
= - C_F K_n  \lim_{\beta \to 1} \ln\left(\frac{1-\beta}{2}\right) + R_n 
= - C_F K_n \lim_{m \to 0} \ln\left(\frac{m^2}{s}\right) + R_n \, ,
\label{masslessP}
\eeq
where $K_n$ for $n=1,2,3,4$ are given in Appendix A, the constants $P_n$ at one, two, and three loops are given in \cite{NK4loop}, and the constants $R_n$ are given by $R_n=P_n-C_F K_n$. We note that the lightlike cusp anomalous dimension is given by $A^{(n)}=C_F K_n$ (see Appendix A).

\mysection{Approximate formulas for $\Gamma_{\rm cusp}$ through four loops}

As already shown in Refs. \cite{NK2loop,NK3loopcusp,NK4loop}, we can construct simple expressions for $\Gamma^{(n)}$ using the formulas for the asymptotic behavior of the cusp anomalous dimension at small and large values of $\beta$. These simple expressions provide excellent approximations to $\Gamma^{(n)}$ for all values of $\beta$. From the asymptotics of the cusp anomalous dimension, we know that $\Gamma^{(n)}$ vanishes at $\beta=0$ and is infinite at $\beta=1$ for all $n$.
The expansion in powers of $\beta$ gives an excellent approximation to $\Gamma^{(n)}$ at small $\beta$. 
On the other hand, in the large-$\beta$ limit ($\beta \to 1$), the higher-loop results are essentially proportional to the one-loop result. Thus, we can derive an approximate expression, denoted as $\Gamma^{(n)}_A$, for all $\beta$ values by starting with the small-$\beta$ expansion of $\Gamma^{(n)}$ (keeping $\beta^2$ and $\beta^4 $ terms), then adding $K_n \, \Gamma^{(1)}$ and subtracting from it its small-$\beta$ expansion:
\beq
\Gamma^{(n)}_A=\Gamma^{(n)}_{\beta^{2,4}}-K_n \, \Gamma^{(1)}_{\beta^{2,4}}
+K_n \, \Gamma^{(1)} 
\label{GammaAn}
\eeq
where we have defined $\Gamma^{(n)}_{\beta^{2,4}}=\Gamma^{(n)}_{\beta^2}+\Gamma^{(n)}_{\beta^4}$. The first two terms on the right-hand side of Eq. (\ref{GammaAn}) largely cancel against each other at large $\beta$, while the last two terms do so at small and medium values of $\beta$.
At one loop, we have $\Gamma^{(1)}_A=\Gamma^{(1)}$ identically. At two loops, the $n_f$ terms in $\Gamma^{(2)}_A$ are exact, but the $C_F C_A$ terms are not exact. At three loops, the $C_F^2 n_f$ and the $C_F n_f^2$  terms in $\Gamma^{(3)}_A$ are exact but the $C_F C_A^2$ and the $C_F C_A n_f$ terms are not exact. At four loops, the $C_F^3 n_f$, $C_F^2 n_f^2$, and $C_F n_f^3$ terms in  $\Gamma^{(4)}_A$ are exact, but the other terms are not exact.

The four-loop approximate formula 
\beq
\Gamma^{(4)}_A=\Gamma^{(4)}_{\beta^{2,4}}-K_4 \, \Gamma^{(1)}_{\beta^{2,4}}
+K_4 \, \Gamma^{(1)} 
\label{GammaA}
\eeq
with the number of colors $N_c=3$ gives numerically the expression 
\beqa
\Gamma^{(4)}_A &=& (-3.749290323 + 1.186688634 \, n_f - 0.022664587 \, n_f^2) \, \beta^2 
\nonumber \\ && \hspace{-5mm}
{}+(-0.290594150 + 0.156331101 \, n_f - 0.002115675 \, n_f^2) \, \beta^4
\nonumber \\ && \hspace{-5mm}
{}+ (60.65142489 - 15.15209803 \, n_f + 0.572980154 \, n_f^2 + 0.009586947 \, n_f^3) \; \Gamma^{(1)} \, ,
\label{GammaA4}
\eeqa
where $\Gamma^{(1)}$ is given by Eq. (\ref{cusp1loop}) with $C_F=4/3$ in QCD.

Next, we present two alternative formulas for the four-loop result. For the first alternative formula, 
in addition to the exact  $C_F^3 n_f$, $C_F^2 n_f^2$, and $C_F n_f^3$ terms, we also use the (previously conjectured but now verified) results for the $C_F^2 C_A n_f$ and $C_F C_A n_f^2$ terms that were given in Section 3.
Then, our first alternative approximate expression for the four-loop massive cusp anomalous dimension is
\beqa
\Gamma^{(4)}_{A \, 1} &=& \Gamma^{(4)}_A
+\Gamma^{(4) \, C_F^2 C_A n_f}-\Gamma^{(4) \, C_F^2 C_A n_f}_{\beta^{2,4}}
+K_4^{C_F C_A n_f} \, \Gamma^{(1)}_{\beta^{2,4}} -K_4^{C_F C_A n_f} \, \Gamma^{(1)}
\nonumber \\ &&  \hspace{-5mm}
{}+\Gamma^{(4) \, C_F C_A n_f^2}-\Gamma^{(4) \, C_F C_A n_f^2}_{\beta^{2,4}}
+K_4^{C_A n_f^2} \, \Gamma^{(1)}_{\beta^{2,4}} -K_4^{C_A n_f^2} \, \Gamma^{(1)}
\label{GammaA1}
\eeqa
where $\Gamma^{(4)}_A$ is given by Eq. (\ref{GammaA}). We can rewrite Eq. (\ref{GammaA1}) more explicitly as
\beqa
\Gamma^{(4)}_{A \, 1} &=& \Gamma^{(4)}_{\beta^{2,4}}-K_4 \, \Gamma^{(1)}_{\beta^{2,4}}
+K_4 \, \Gamma^{(1)}
+\left(2 K_3^{C_F n_f}+\frac{19}{81} n_f^2 T_F^2\right) (\Gamma^{(2)}-K_2 \, \Gamma^{(1)})
\nonumber \\ &&  \hspace{-5mm}
{}-\Gamma^{(4) \, C_F^2 C_A n_f}_{\beta^{2,4}}
-\Gamma^{(4) \, C_F C_A n_f^2}_{\beta^{2,4}}
+\left(K_4^{C_F C_A n_f}+K_4^{C_A n_f^2}\right) \, \Gamma^{(1)}_{\beta^{2,4}}
\label{GammaA1ext}
\eeqa
where expressions for the various terms and constants in it are given in the Appendices. 
  
For the second alternative formula, we further add the exact $\beta^6$ terms in the expansion of the $d_F d_F n_f$ terms. Using the results in Ref. \cite{BGHS}, we calculate the $\beta^6$ terms in the small-$\beta$ expansion of the $d_F d_F n_f$ color structure at four loops (see Eq. (\ref{dFdFb6}) in Appendix B).

Then, our second alternative expression for the four-loop massive cusp anomalous dimension is 
\beq
\Gamma^{(4)}_{A \, 2} = \Gamma^{(4)}_{A \, 1}+\Gamma^{(4)\, d_F d_F n_f}_{\beta^6}-K_4^{d_F d_F n_f} \, \Gamma^{(1)}_{\beta^6}
\label{GammaA2}
\eeq
where $\Gamma^{(4)}_{A \, 1}$ is given by Eq. (\ref{GammaA1}). 

The approximations depend critically on the finite and small range of $\beta$ from 0 to 1 (as opposed to the infinite range of $\theta$) . Of course, at the end one can still reexpress the approximate expressions for $\Gamma^{(n)}$ in terms of $\theta$ with the simple substitution $\beta=\tanh(\theta/2)$. 

\section{Numerical tests of the approximations}

Next, we study the quality of the approximations by comparing the difference between approximate and exact results. 
We begin with a study at two loops and three loops before moving to four loops. We define the fractional deviations of the approximate results from the exact results as 
$(\Gamma_A^{(2)}-\Gamma^{(2)})/\Gamma^{(2)}$ at two loops and $(\Gamma_A^{(3)}-\Gamma^{(3)})/\Gamma^{(3)}$ at three loops, 
and we plot these deviations versus $\beta$ in the plots below. As we will see, these deviations are remarkably small.

\begin{figure}[h!]
\begin{center}
\includegraphics[width=85mm]{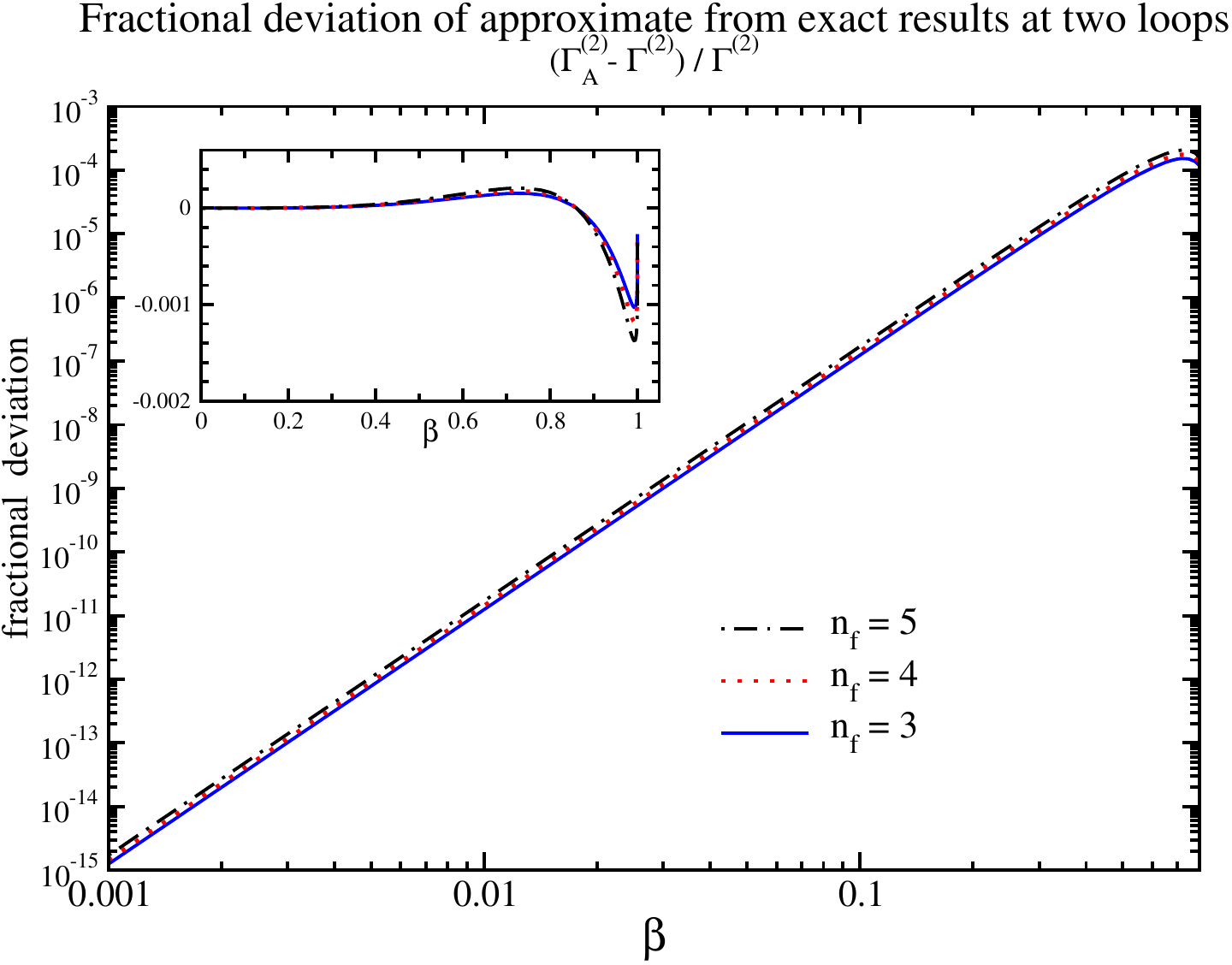}
\hspace{5mm}
\includegraphics[width=85mm]{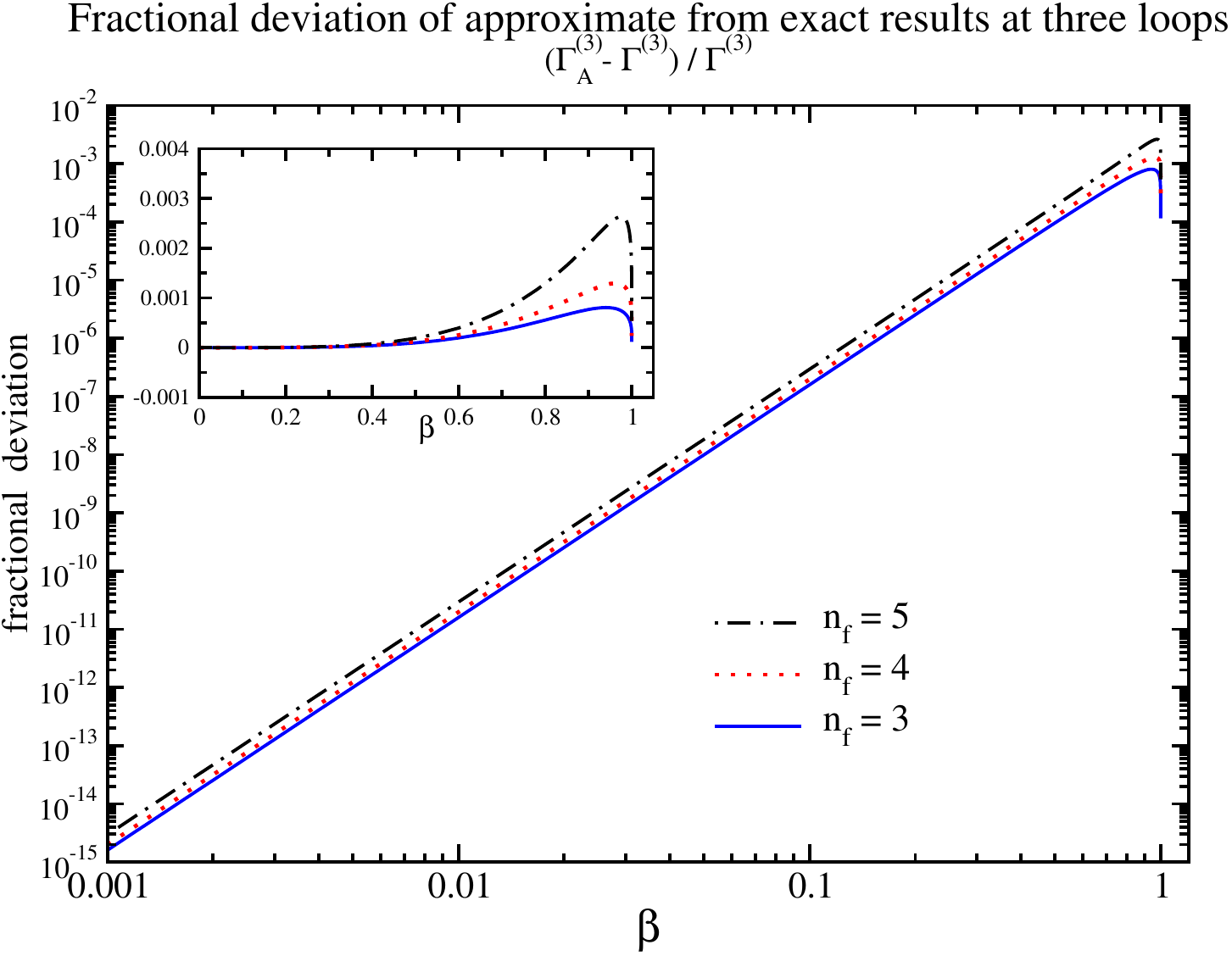}
\caption{Fractional deviations of approximate from exact results for the cusp anomalous dimension at two loops (left) and three loops (right) for $n_f=3$, 4, and 5.}
\label{dev2l3lcuspallnf}
\end{center}
\end{figure}

In Fig. \ref{dev2l3lcuspallnf} we plot the fractional deviations of the approximate results from the exact results for the cusp anomalous dimension at two and three loops for $n_f=3$, $n_f=4$, and $n_f=5$. The main plots use logarithmic scales starting at $\beta=0.001$, while the insets use linear scales starting at a $\beta$ value of 0. At two loops, the fractional deviations take both positive and negative values, i.e. the approximate results can be slightly higher or slightly lower than the exact ones depending on the value of $\beta$ and, hence, in the logarithmic plot at two loops we go up to $\beta=0.8$. At three loops the fractional deviations are uniformly positive for all three $n_f$ values, i.e. the approximate results are slightly higher than the exact ones. We see that the deviations are extremely small at low values of $\beta$, of ${\cal O}(10^{-15})$ for $\beta=0.001$, at both two and three loops, for all three values of $n_f$, and they remain very small throughout. At $\beta=0.01$ they are of ${\cal O}(10^{-11})$ and at $\beta=0.1$ they are of ${\cal O}(10^{-7})$. It is also remarkable that the fractional deviations at two loops and three loops are very similar to each other for $n_f=3$, 4, 5 up to $\beta \approx 0.5$.

The inset plots in Fig. \ref{dev2l3lcuspallnf} display the fractional deviations with linear scales for both axes for $\beta$ values from 0 to 0.9999999999. At large values of $\beta$, the two-loop fractional deviations are negative while the three-loop deviations remain positive throughout. The absolute value of the maximum fractional deviation at two loops is reached at $\beta=0.993$ for all three $n_f$ values: it is $1.03 \times 10^{-3}$ for $n_f=3$, $1.18 \times 10^{-3}$ for $n_f=4$, and $1.38 \times 10^{-3}$ for $n_f=5$. The maximum fractional deviation at three loops is $8.1 \times 10^{-4}$ at $\beta=0.941$ for $n_f=3$, $1.29 \times 10^{-3}$ at $\beta=0.962$ for $n_f=4$,  and $2.63 \times 10^{-3}$ at $\beta=0.975$ for $n_f=5$. 

\begin{figure}[h!]
\begin{center}
\includegraphics[width=85mm]{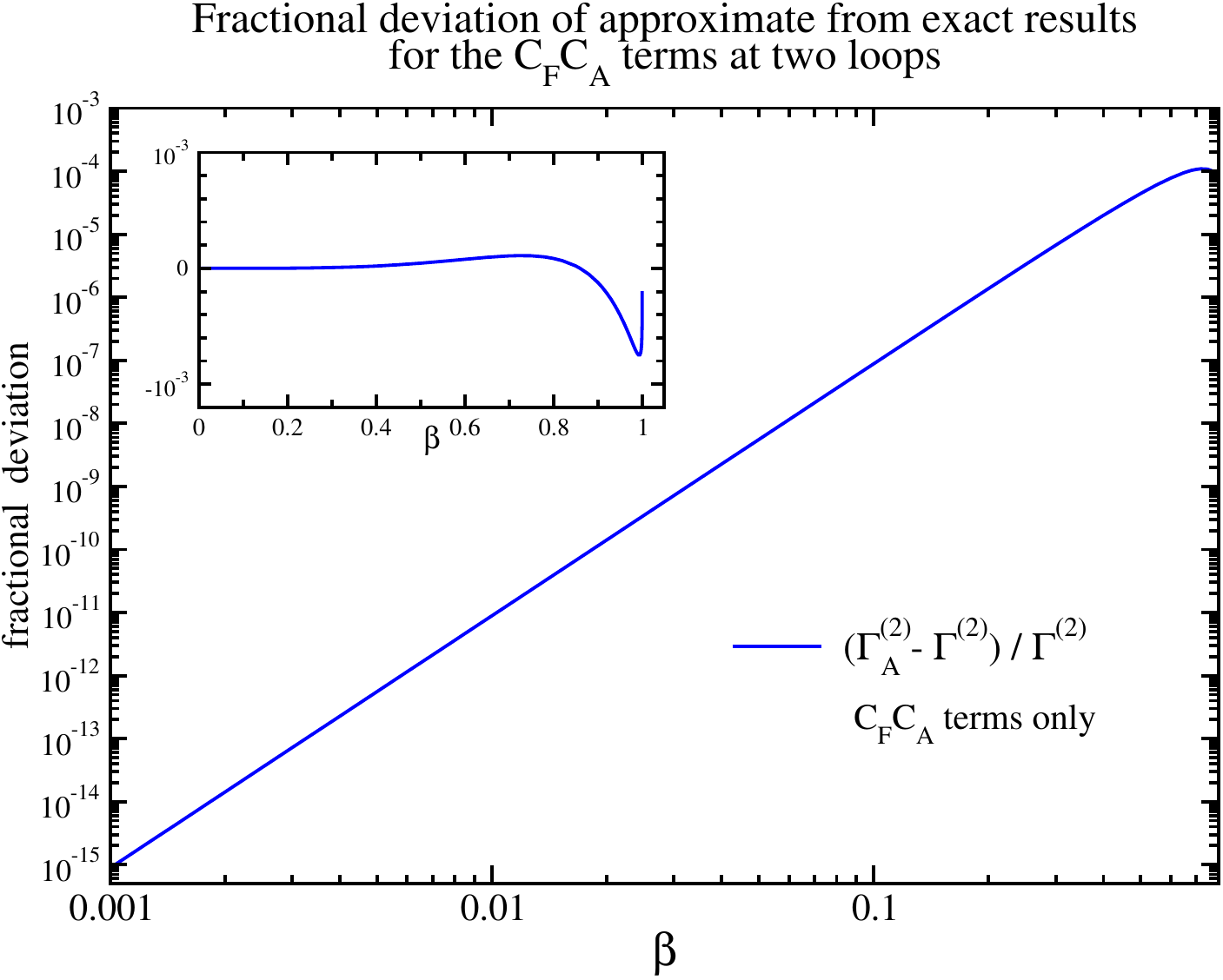}
\hspace{5mm}
\includegraphics[width=85mm]{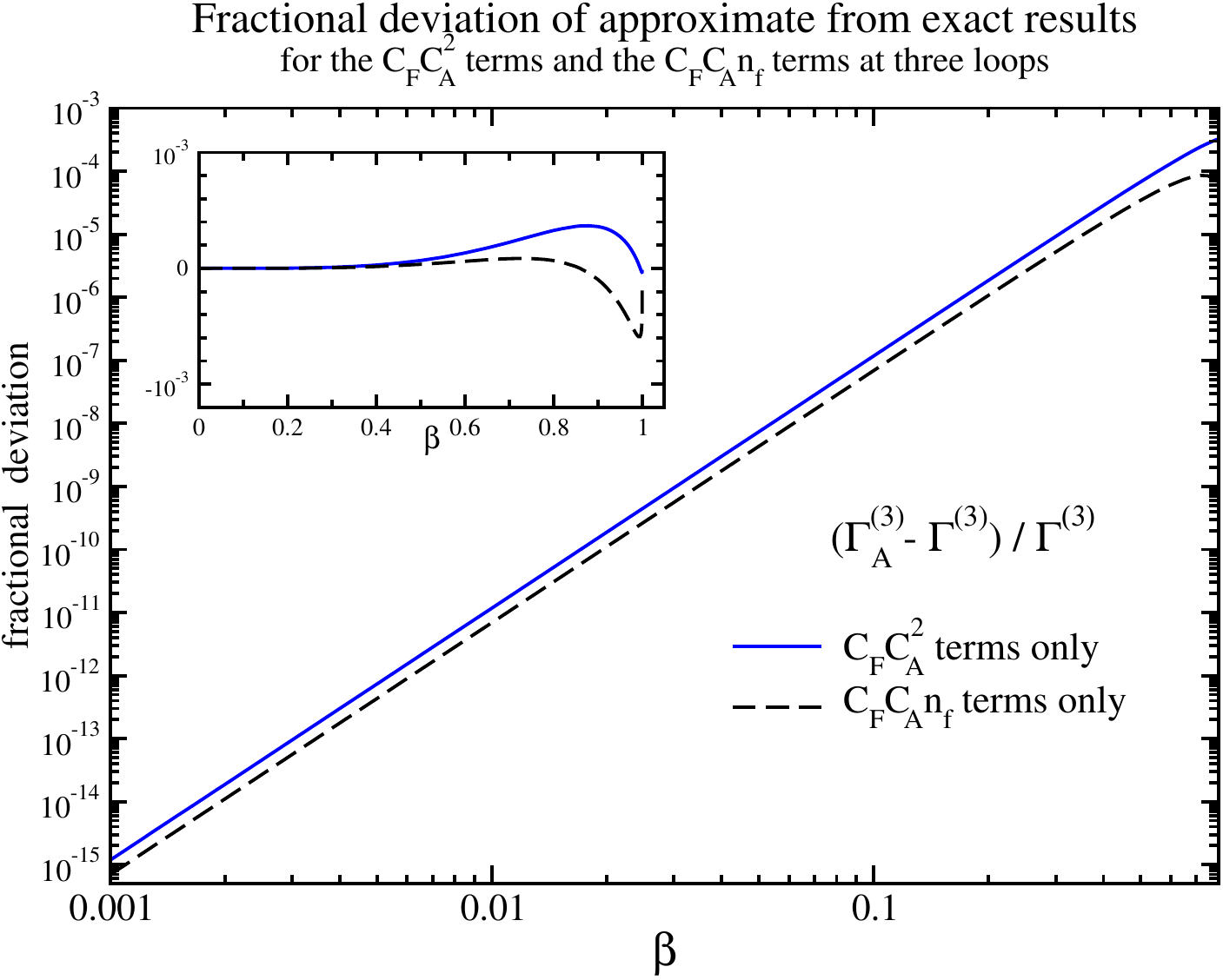}
\caption{Fractional deviations of approximate from exact results for the cusp anomalous dimension at two loops for the $C_F C_A$ terms (left) and at three loops for the $C_F C_A^2$ and the $C_F C_A n_f$ terms (right).}
\label{dev2l3lcolor}
\end{center}
\end{figure}

In Fig. \ref{dev2l3lcolor} we plot the fractional deviations of the approximate results from the exact results for the cusp anomalous dimension at two loops (left) and three loops (right) for separate color terms. Here, the comparisons are independent of the number of flavors. In the two-loop result, we compare the approximation for the $C_F C_A$ terms with the exact ones for that color structure. We see that the deviation takes both positive and negative values depending on the value of $\beta$. In the three-loop result, we compare the approximations for the $C_F C_A^2$ terms and the $C_F C_A n_f$ terms with the corresponding exact ones for these color structures. For both of these color structures, the deviations can take positive and negative values. Again, we note the excellence of the approximation for all these color structures separately at both loop orders.

Next, we make comparisons between exact and approximate results at four loops. The exact results are slightly higher than the approximate results for all three $n_f$ values and, thus, we plot the positive fractional deviation $(\Gamma^{(4)}-\Gamma_A^{(4)})/\Gamma^{(4)}$. We also compare the other two new approximations with the original approximation.

\begin{figure}[h!]
\begin{center}
\includegraphics[width=85mm]{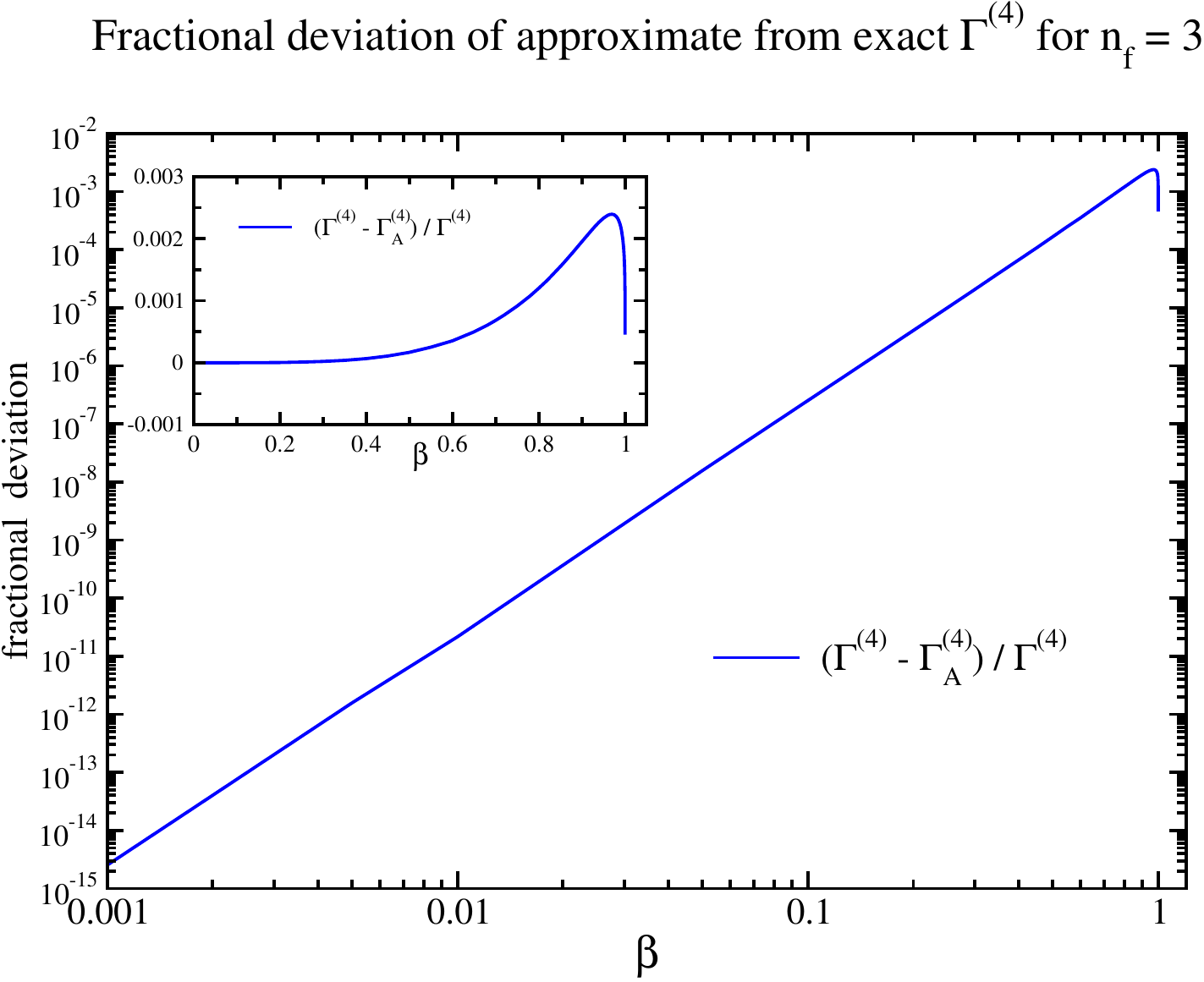}
\hspace{5mm}
\includegraphics[width=85mm]{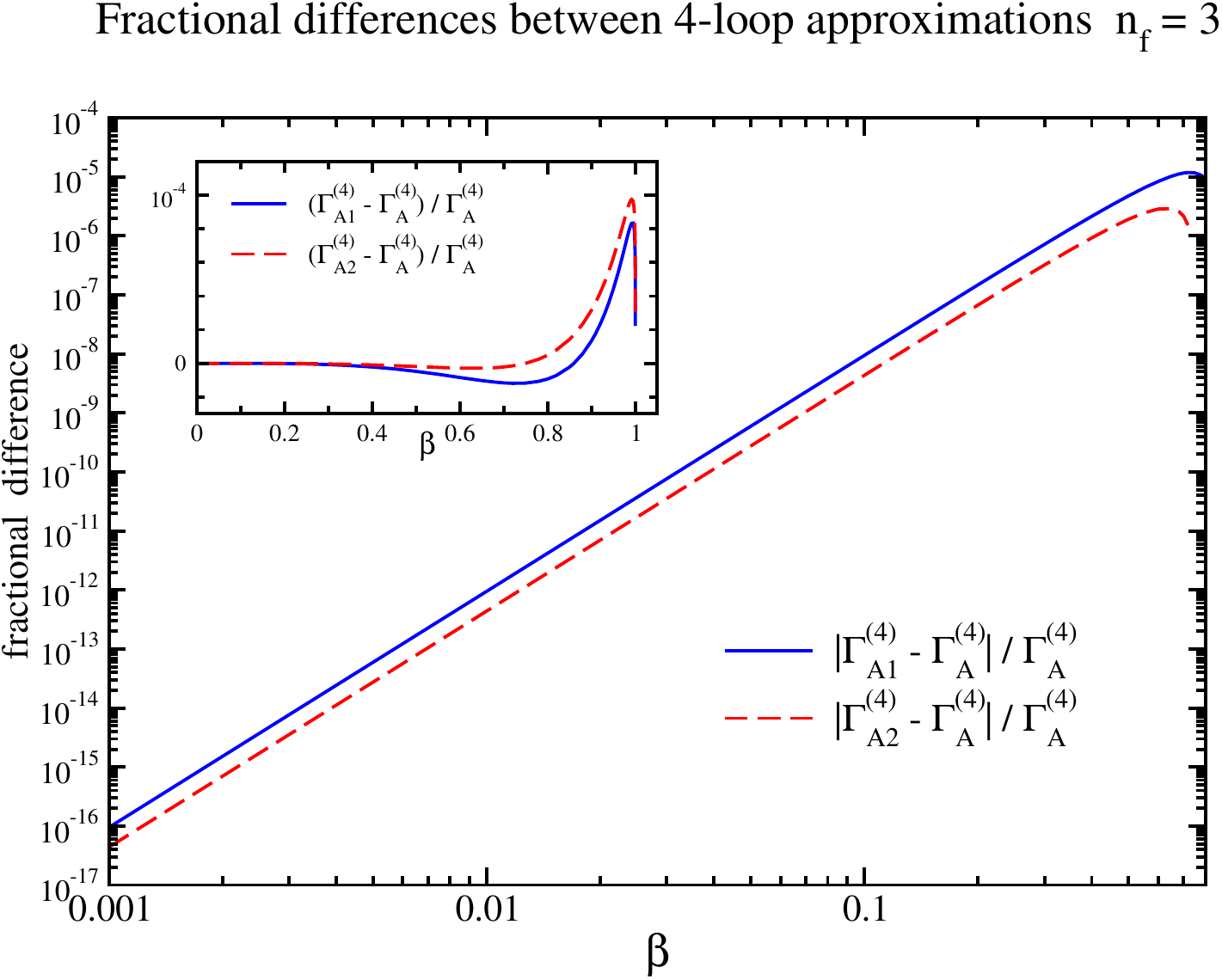}
\caption{Fractional deviations of approximate from exact results for the cusp anomalous dimension at four loops for $n_f=3$ (left), and fractional differences between the three approximate four-loop results with $n_f=3$ (right).}
\label{dev4EAcuspnf3}
\end{center}
\end{figure}

We begin with $n_f=3$, which is relevant to calculations for charm quark production.
In Fig. \ref{dev4EAcuspnf3}, the left plot shows the fractional deviations of the approximate result from the exact result for the cusp anomalous dimension at four loops for $n_f=3$. We see that the approximation is, again, superb. The fractional deviation is of ${\cal O}(10^{-15})$ at $\beta=0.001$, of ${\cal O}(10^{-11})$ at 
$\beta=0.01$, and of ${\cal O}(10^{-7})$ at $\beta=0.1$. What is truly remarkable about these numbers is not only the extraordinary accuracy of the four-loop approximation but also its similarity to the two-loop and three-loop cases. The maximum fractional deviation at four loops with $n_f=3$ is reached at $\beta=0.97$ and 
it is $2.4 \times 10^{-3}$.

In the right plot of Fig. \ref{dev4EAcuspnf3}, we show the fractional differences between the three approximate results at four loops with $n_f=3$. The fractional differences between either of the two new approximations, $\Gamma^{(4)}_{A \, 1}$ and $\Gamma^{(4)}_{A \, 2}$, and the original approximation $\Gamma^{(4)}_A$
can take both positive and negative values and, more importantly, they are much smaller, by an order of magnitude or more, than the already miniscule difference between the exact result and $\Gamma^{(4)}_A$. Therefore, all three approximations work exceedingly well and, given the simplicity and universality of the original approximation for all loop orders, it remains the preferred overall approach.

\begin{figure}[h!]
\begin{center}
\includegraphics[width=85mm]{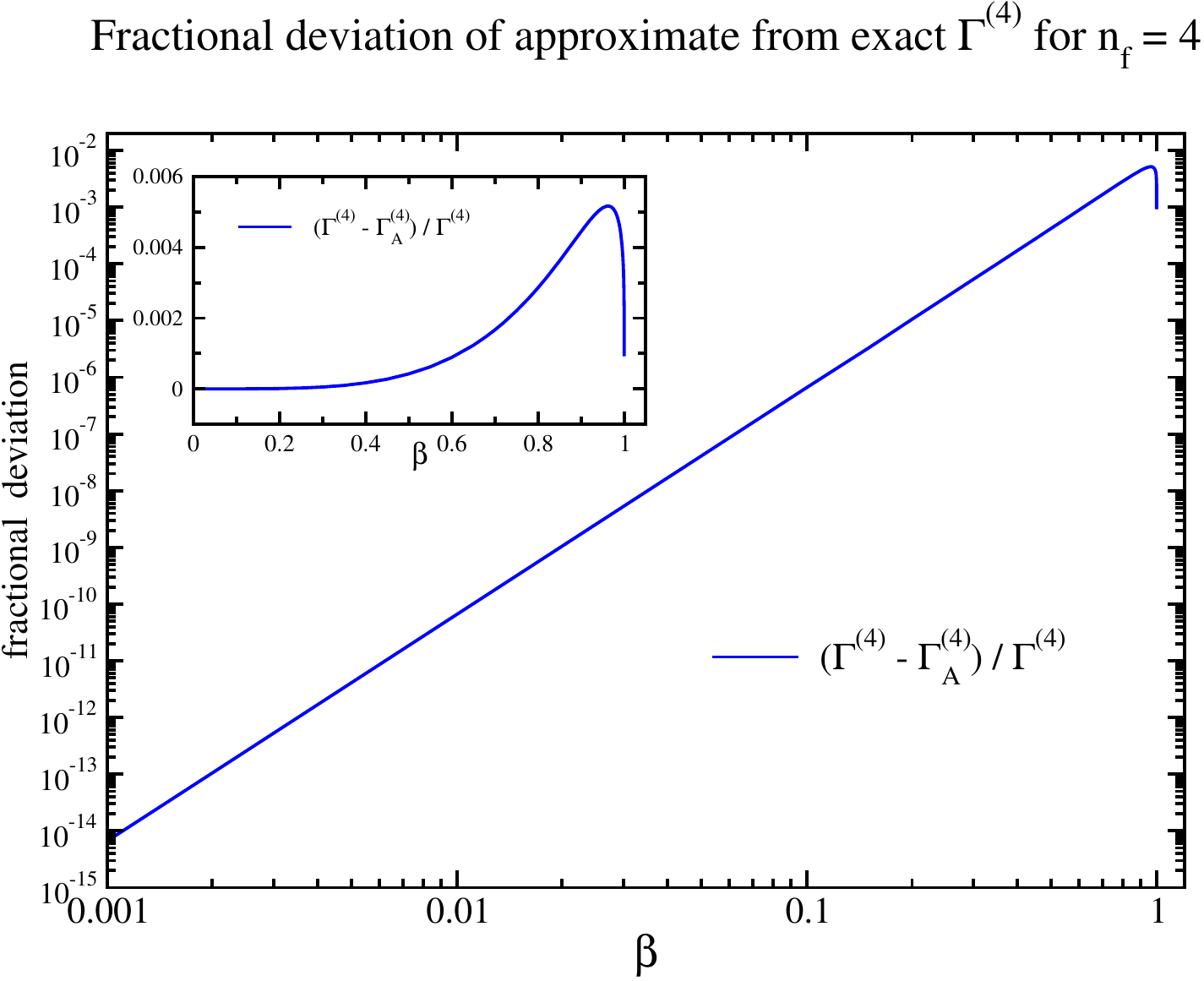}
\hspace{5mm}
\includegraphics[width=85mm]{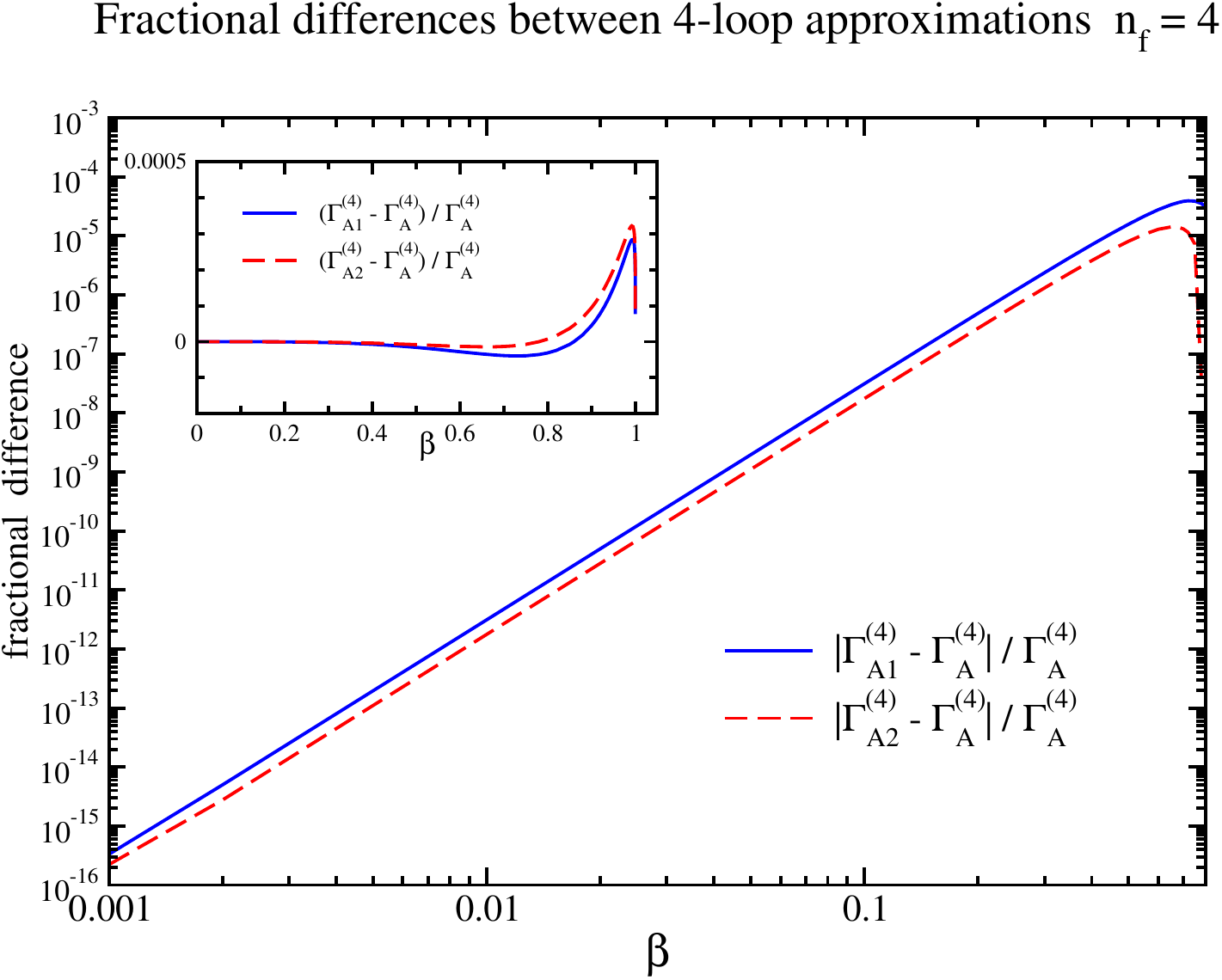}
\caption{Fractional deviations of approximate from exact results for the cusp anomalous dimension at four loops for $n_f=4$ (left), and fractional differences between the three approximate four-loop results with $n_f=4$ (right).}
\label{dev4EAcuspnf4}
\end{center}
\end{figure}

We continue with $n_f=4$, which is relevant to calculations for bottom quark production.
In Fig. \ref{dev4EAcuspnf4}, the left plot shows the fractional deviation of the approximate from the exact result for the four-loop cusp anomalous dimension for $n_f=4$. 
The deviation is a bit higher than for $n_f=3$, but the approximation remains superb. The fractional deviation is less than $10^{-14}$ at $\beta=0.001$, less than $10^{-10}$ at $\beta=0.01$, and less than $10^{-6}$ at $\beta=0.1$. The maximum fractional deviation at four loops with $n_f=4$ is reached at $\beta \approx 0.965$ and it is $5.2 \times 10^{-3}$.

We also display the fractional differences between the three approximate results at four loops with $n_f=4$ in the right plot of Fig. \ref{dev4EAcuspnf4}. The differences 
are one or two orders of magnitude smaller than the differences between the exact and approximate results and, as was also the case for $n_f=3$, they can take positive and negative values depending on the value of $\beta$. 

\begin{figure}[h!]
\begin{center}
\includegraphics[width=85mm]{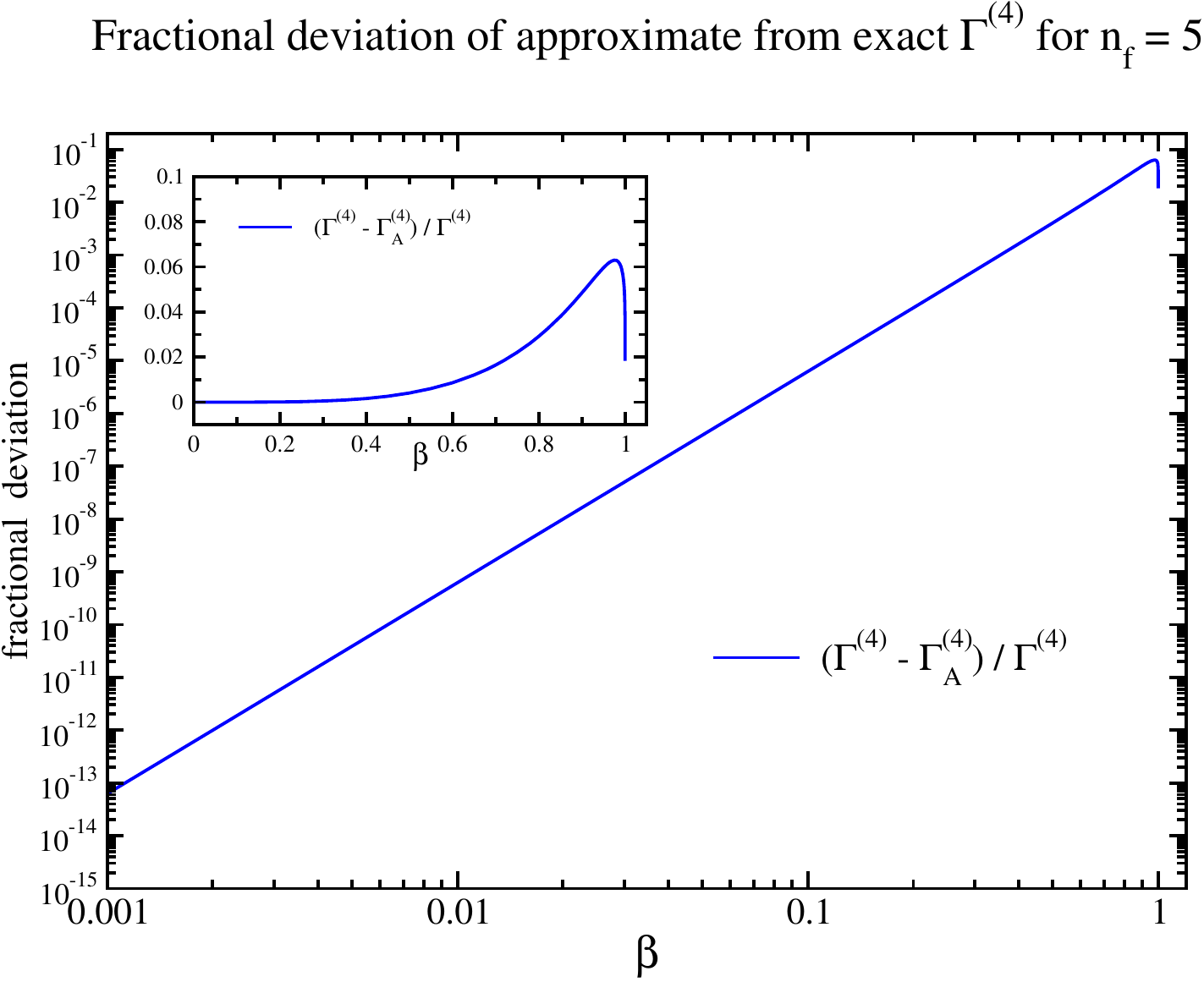}
\hspace{5mm}
\includegraphics[width=85mm]{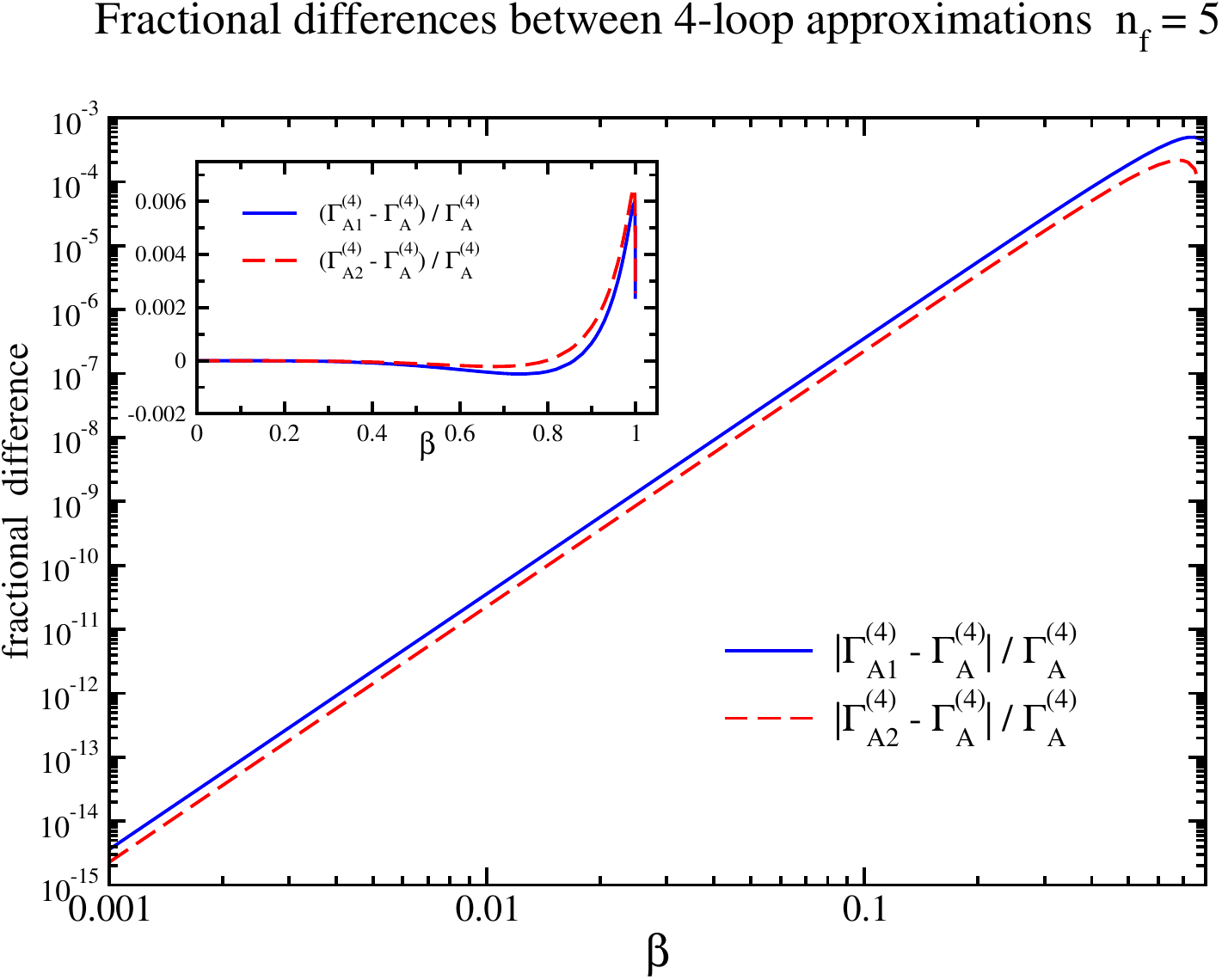}
\caption{Fractional deviations of approximate from exact results for the cusp anomalous dimension at four loops for $n_f=5$ (left), and fractional differences between the three approximate four-loop results with $n_f=5$ (right).}
\label{dev4EAcuspnf5}
\end{center}
\end{figure}

Last, we study the results for the case $n_f=5$, which is relevant to calculations for top quark production.
In Fig. \ref{dev4EAcuspnf5}, we display the fractional deviations between the exact and the approximate results for the four-loop cusp anomalous dimension with $n_f=5$ in the plot on the left. The deviation is a bit higher than for $n_f=4$, but the approximation is still excellent. The fractional deviation is less than $10^{-13}$ at $\beta=0.001$, less than $10^{-9}$ at $\beta=0.01$, and less than $10^{-5}$ at $\beta=0.1$. The maximum fractional deviation at four loops with $n_f=5$ is reached at 
$\beta \approx 0.975$ and it is $6.3 \times 10^{-2}$. 

On the plot on the right of Fig. \ref{dev4EAcuspnf5}, we also show the fractional differences between the three approximate results for the four-loop cusp anomalous dimension with $n_f=5$. As before, the differences are one or two orders of magnitude smaller than the differences between the exact and approximate results and they can take positive and negative values depending on the value of $\beta$. 

Finally, we note that attempts at other approximation methods, e.g. using Pade approximants, have not produced a better numerical accuracy than the approximations studied in this paper. Furthermore, the original approximation is superior in its simplicity (many orders of magnitude simpler formula than the exact result at four loops) and its general applicability to any loop order. 

\mysection{Conclusions}

We have provided a comprehensive study of the four-loop cusp anomalous dimension in massive QCD. The complete exact four-loop result has been presented as a sum over nine distinct color structures involving numerous multiple polylogarithms of weight up to seven. The result is in agreement with previous partial calculations and  conjectures, and with expressions valid in the limits of small and large quark velocities.

An approximation method for the massive cusp anomalous dimension at all loops that is based on its asymptotic behavior at small and large quark velocities has been extensively studied. The approximate results have been compared to exact results at two and three loops as well as the new exact results at four loops.

The approximation method predicts numerically the exact results at two, three, and four loops astonishingly well. The consistent excellence of the results across three different perturbative orders and three different number of flavors as well as separate color structures validates the utility and robustness of the method. 
The method is in general applicable to an arbitrary number of loops. Given that the complete four-loop expression is many orders of magnitude more complicated than the simple approximate result, and given the extraordinary accuracy of the approximation, one may prefer to use the approximation method for numerical purposes when computational speed is a consideration.  

The cusp anomalous dimension is an essential component of calculations of soft anomalous dimensions that are employed in soft-gluon resummations and calculations of approximate  higher-order corrections for top-quark production and other heavy quark processes. Thus, the new complete four-loop results for the massive cusp anomalous dimension mark a milestone in perturbative calculations and improve the theoretical understanding of the infrared behavior of QCD. 

\section*{Acknowledgements}
This material is based upon work supported by the National Science Foundation under Grant No. PHY 2112025. 
OpenAI's GPT-6.3 Astra was used in the calculations of the exact four-loop results.

\appendix

\mysection{Light-like cusp anomalous dimension}

The light-like cusp anomalous dimension is $A^{(n)}=C_F K_n$
where $C_F=(N_c^2-1)/2N_c$ with $N_c$ the number of colors.

At one loop $K_1=1$ and at two-loops \cite{KT82}
\beq
K_2=C_A \left(\frac{67}{36}-\frac{\zeta_2}{2}\right)-\frac{5}{9} n_f T_F \, ,
\label{K2}
\eeq
where $C_A=N_c$, $\zeta_2=\pi^2/6$, $T_F=1/2$, and $n_f$ is the number of light-quark flavors.

At three loops \cite{MVV04}
\beqa
K_3 &=& C_A^2\left(\frac{245}{96}-\frac{67}{36}\zeta_2
+\frac{11}{24}\zeta_3+\frac{11}{8}\zeta_4 \right)
+C_F n_f T_F \left(-\frac{55}{48}+\zeta_3 \right)
\nonumber \\ && \hspace{-5mm}
{}+C_A n_f T_F \left(-\frac{209}{216}+\frac{5}{9}\zeta_2
-\frac{7}{6}\zeta_3\right)-\frac{1}{27}n_f^2 T_F^2 \, ,
\label{K3}
\eeqa
with $\zeta_3=1.202056903 \cdots$ and $\zeta_4=\pi^4/90$.
We also define
\beq
K_3^{C_F n_f}=C_F n_f T_F \left(-\frac{55}{48}+\zeta_3 \right)
\label{K3CFnf}
\eeq
which is used in Eqs. (\ref{cf2canf}) and  (\ref{GammaA1ext}).

At four loops  \cite{HKM,MPS}
\beqa
K_4 &=& C_A^3 \left(\frac{42139}{10368}-\frac{5525}{1296}\zeta_2
+\frac{1309}{432}\zeta_3+\frac{451}{64}\zeta_4
-\frac{451}{288}\zeta_5-\frac{313}{96}\zeta_6 
-\frac{11}{24}\zeta_2\zeta_3-\frac{\zeta_3^2}{16} \right) 
\nonumber \\ && \hspace{-5mm} 
{}+C_F^2 n_f T_F \left(\frac{143}{288}+\frac{37}{24} \zeta_3
-\frac{5}{2} \zeta_5\right)
+C_F C_A n_f T_F \left(-\frac{17033}{5184}+\frac{55}{48}\zeta_2
+\frac{29}{9}\zeta_3-\frac{11}{8}\zeta_4
+\frac{5}{4}\zeta_5-\zeta_2 \zeta_3 \right)
\nonumber \\ && \hspace{-5mm} 
{}+C_A^2 n_f T_F \left(-\frac{24137}{10368}
+\frac{635}{324} \zeta_2-\frac{361}{54}\zeta_3
-\frac{11}{24}\zeta_4+\frac{131}{72}\zeta_5+\frac{7}{6}\zeta_2\zeta_3 \right)
+C_F n_f^2 T_F^2 \left(\frac{299}{648}-\frac{10}{9} \zeta_3
+\frac{\zeta_4}{2} \right)
\nonumber \\ && \hspace{-5mm}  
{}+C_A n_f^2 T_F^2 \left(\frac{923}{5184}-\frac{19}{162}\zeta_2
+\frac{35}{27}\zeta_3-\frac{7}{12}\zeta_4\right)
+n_f^3 T_F^3 \left(-\frac{1}{81}+\frac{2}{27}\zeta_3 \right)
\nonumber \\ && \hspace{-5mm} 
{}+\frac{d_F^{abcd} d_F^{abcd}}{C_F N_c} n_f \left(\zeta_2 
-\frac{\zeta_3}{3}-\frac{5}{3}\zeta_5\right)
+\frac{d_F^{abcd} d_A^{abcd}}{C_F N_c} \left(-\frac{\zeta_2}{2}+\frac{\zeta_3}{6} 
+\frac{55}{12}\zeta_5-\frac{31}{8}\zeta_6-\frac{3}{2}\zeta_3^2\right) 
\label{K4}
\eeqa
where $\zeta_5=1.036927755\cdots$, $\zeta_6=\pi^6/945$, $d_F^{abcd} d_F^{abcd}/(C_F N_c)=(N_c^4-6N_c^2+18)/(48 N_c^2)$, and $d_F^{abcd} d_A^{abcd}/(C_F N_c)=N_c(N_c^2+6)/24$.

We also define separately the following terms of $K_4$ since they are used in the main text:
\beq
K_4^{C_F^2  n_f}=C_F^2 n_f T_F \left(\frac{143}{288}+\frac{37}{24} \zeta_3-\frac{5}{2} \zeta_5\right) \, ,
\label{K4CF2nf}
\eeq
\beq
K_4^{C_F  n_f^2}=C_F n_f^2 T_F^2 \left(\frac{299}{648}-\frac{10}{9} \zeta_3
+\frac{\zeta_4}{2} \right) \, ,
\label{K4CFnf2}
\eeq
\beq
K_4^{n_f^3}=n_f^3 T_F^3 \left(-\frac{1}{81}+\frac{2}{27}\zeta_3 \right) \, ,
\label{K4nf3}
\eeq
\beq
K_4^{C_F C_A n_f}=C_F C_A n_f T_F \left(-\frac{17033}{5184}+\frac{55}{48}\zeta_2
+\frac{29}{9}\zeta_3-\frac{11}{8}\zeta_4
+\frac{5}{4}\zeta_5-\zeta_2 \zeta_3 \right) \, ,
\label{K4CFCAnf}
\eeq
\beq
K_4^{C_A n_f^2}=C_A n_f^2 T_F^2 \left(\frac{923}{5184}-\frac{19}{162}\zeta_2
+\frac{35}{27}\zeta_3-\frac{7}{12}\zeta_4\right) \, ,
\label{K4CAnf2}
\eeq
and
\beq 
K_4^{d_F d_F n_f}=\frac{d_F^{abcd} d_F^{abcd}}{C_F N_c} n_f \left(\zeta_2 
-\frac{\zeta_3}{3}-\frac{5}{3}\zeta_5\right) \, .
\label{K4dFdF}
\eeq

\mysection{Small-$\beta$ expansion of $\Gamma_{\rm cusp}$ through four loops}

For small $\beta$, we can expand the cusp anomalous dimension around $\beta=0$ \cite{NK2loop,NK2lp,NK3loopcusp} as
\beq
\Gamma^{(n)}=\Gamma^{(n)}_{\beta^2}+\Gamma^{(n)}_{\beta^4}+\Gamma^{(n)}_{\beta^6}+{\cal O}(\beta^8) \, ,
\eeq
and we find at one loop
\beq
\Gamma^{(1)}_{\beta^2}=\frac{4}{3}C_F \beta^2 \, ,
\label{G1b2}
\eeq
\beq
\Gamma^{(1)}_{\beta^4}=\frac{8}{15}C_F \beta^4 \, ,
\label{G1b4}
\eeq
\beq
\Gamma^{(1)}_{\beta^6}= \frac{12}{35}C_F \beta^6 \, .
\label{G1b6}
\eeq

We also define
\beq
\Gamma^{(1)}_{\beta^{2,4}}=\Gamma^{(1)}_{\beta^2}+\Gamma^{(1)}_{\beta^4}=\frac{4}{3}C_F \beta^2+\frac{8}{15}C_F \beta^4 \, ,
\eeq
which is used in Eqs. (\ref{GammaAn}), (\ref{GammaA}), (\ref{GammaA1}), and (\ref{GammaA1ext}).

Results for the expansion through $\beta^4$ at two, three, and four loops have been given in \cite{NK4loop}.

Below, we present the four-loop results through $\beta^4$ for completeness. We have  
\beqa
\Gamma^{(4)}_{\beta^2}&=& \beta^2 \left[ C_F C_A^3 \left(\frac{89011}{7776}-\frac{17953}{972}\zeta_2+\frac{1189}{324}\zeta_3+\frac{4841}{144}\zeta_4-\frac{155}{72}\zeta_5-\frac{175}{12}\zeta_6-\frac{8}{9} \zeta_2 \zeta_3 \right) \right.
\nonumber \\ && \quad \,
{}+C_F^2 C_A n_f T_F \left(-\frac{25943}{3888}+\frac{55}{18} \zeta_2 +\frac{170}{27} \zeta_3 -\frac{11}{6}\zeta_4+\frac{5}{3}\zeta_5-\frac{8}{3} \zeta_2 \zeta_3 \right)
\nonumber \\ && \quad \,
{}+C_F C_A^2 n_f T_F \left(-\frac{48161}{7776}+\frac{1846}{243} \zeta_2 -\frac{3611}{324} \zeta_3 -\frac{55}{9}\zeta_4+\frac{55}{18}\zeta_5+\frac{28}{9} \zeta_2 \zeta_3 \right)
\nonumber \\ && \quad \,
{}+C_F^3 n_f T_F \left(\frac{143}{216}+\frac{37}{18} \zeta_3 -\frac{10}{3} \zeta_5 \right)
+C_F^2 n_f^2 T_F^2 \left(\frac{299}{486}-\frac{40}{27} \zeta_3 +\frac{2}{3}\zeta_4 \right)
\nonumber \\ && \quad \,
{}+C_F C_A n_f^2 T_F^2 \left(\frac{1835}{3888}-\frac{76}{243} \zeta_2+\frac{140}{81} \zeta_3 -\frac{7}{9}\zeta_4 \right)
+C_F n_f^3 T_F^3 \left(-\frac{4}{243}+\frac{8}{81} \zeta_3 \right)
\nonumber \\ && \quad \, \left.
{}+\frac{d_F^{abcd} d_F^{abcd}}{N_c} n_f \left(-\frac{20}{9} \zeta_2 -\frac{50}{3} \zeta_4 +\frac{32}{3} \zeta_2 \zeta_3 \right)
+\frac{d_F^{abcd} d_A^{abcd}}{N_c} \left(-\frac{2}{9} \zeta_2 +\frac{80}{3} \zeta_4 +14 \zeta_6-\frac{68}{3} \zeta_2 \zeta_3 \right) \right]
\nonumber \\
\label{4lb2}
\eeqa 
and
\beqa
\Gamma^{(4)}_{\beta^4}&=& \beta^4 \left[ C_F C_A^3 \left(\frac{42813919}{4374000}-\frac{286153}{36450}\zeta_2-\frac{507971}{60750}\zeta_3+\frac{68987}{5400}\zeta_4+\frac{2351}{540}\zeta_5-\frac{35}{6}\zeta_6+\frac{692}{675} \zeta_2 \zeta_3 \right) \right.
\nonumber \\ && \quad \,
{}+C_F^2 C_A n_f T_F \left(-\frac{26603}{9720}+\frac{11}{9} \zeta_2 +\frac{116}{45} \zeta_3 -\frac{11}{15}\zeta_4+\frac{2}{3}\zeta_5-\frac{16}{15} \zeta_2 \zeta_3 \right)
\nonumber \\ && \quad \,
{}+C_F C_A^2 n_f T_F \left(-\frac{17835961}{4374000}+\frac{18821}{6075} \zeta_2 -\frac{16969}{6750} \zeta_3 -\frac{2164}{675}\zeta_4+\frac{181}{135}\zeta_5+\frac{776}{675} \zeta_2 \zeta_3 \right)
\nonumber \\ && \quad \,
{}+C_F^3 n_f T_F \left(\frac{143}{540}+\frac{37}{45} \zeta_3 -\frac{4}{3} \zeta_5 \right)
+C_F^2 n_f^2 T_F^2 \left(\frac{299}{1215}-\frac{16}{27} \zeta_3 +\frac{4}{15}\zeta_4 \right)
\nonumber \\ && \quad \,
{}+C_F C_A n_f^2 T_F^2 \left(\frac{17123}{87480}-\frac{152}{1215} \zeta_2+\frac{56}{81} \zeta_3 -\frac{14}{45}\zeta_4 \right)
+C_F n_f^3 T_F^3 \left(-\frac{8}{1215}+\frac{16}{405} \zeta_3 \right)
\nonumber \\ && \quad \,
{}+\frac{d_F^{abcd} d_F^{abcd}}{N_c} n_f \left(-\frac{92}{225}-\frac{752}{225} \zeta_2 +\frac{1136}{225} \zeta_3 -\frac{12}{5} \zeta_4-\frac{64}{9} \zeta_5+\frac{1088}{225} \zeta_2 \zeta_3 \right)
\nonumber \\ && \quad \, \left.
{}+\frac{d_F^{abcd} d_A^{abcd}}{N_c} \left(\frac{32}{243}-\frac{6892}{1215} \zeta_2 +\frac{2264}{405} \zeta_3+\frac{56}{45} \zeta_4 -\frac{56}{9} \zeta_5 +\frac{28}{5} \zeta_6+\frac{104}{225} \zeta_2 \zeta_3 \right) \right] \, .
\nonumber \\
\label{4lb4}
\eeqa 

The sum of the four-loop $\beta^2$ and $\beta^4$ terms with $C_F^2 C_A n_f$ color coefficient are given, using Eqs. (\ref{4lb2}) and (\ref{4lb4}), by
\beqa
\Gamma^{(4)\, C_F^2 C_A n_f}_{\beta^{2,4}} &=& \beta^2 \, C_F^2 C_A n_f T_F \left(-\frac{25943}{3888}+\frac{55}{18} \zeta_2 +\frac{170}{27} \zeta_3 -\frac{11}{6}\zeta_4+\frac{5}{3}\zeta_5-\frac{8}{3} \zeta_2 \zeta_3 \right)
\nonumber \\ && \hspace{-5mm}
{}+\beta^4 \, C_F^2 C_A n_f T_F \left(-\frac{26603}{9720}+\frac{11}{9} \zeta_2 +\frac{116}{45} \zeta_3 -\frac{11}{15}\zeta_4+\frac{2}{3}\zeta_5-\frac{16}{15} \zeta_2 \zeta_3 \right) \, ,
\eeqa
and this term is used in Eqs. (\ref{GammaA1}) and (\ref{GammaA1ext}).

The sum of the four-loop $\beta^2$ and $\beta^4$ terms with $C_F C_A n_f^2$ color coefficient are given, using Eqs. (\ref{4lb2}) and (\ref{4lb4}), by
\beqa
\Gamma^{(4)\, C_F C_A n_f^2}_{\beta^{2,4}} &=& \beta^2 \, C_F C_A n_f^2 T_F^2 \left(\frac{1835}{3888}-\frac{76}{243} \zeta_2+\frac{140}{81} \zeta_3 -\frac{7}{9}\zeta_4 \right)
\nonumber \\ && \hspace{-5mm}
{}+\beta^4 \, C_F C_A n_f^2 T_F^2 \left(\frac{17123}{87480}-\frac{152}{1215} \zeta_2+\frac{56}{81} \zeta_3 -\frac{14}{45}\zeta_4 \right) \, ,
\eeqa
and this term is used in Eqs. (\ref{GammaA1}), and (\ref{GammaA1ext}).

The four-loop $\beta^6$ terms with $d_F d_F$ color coefficient are given by
\beq
\Gamma^{(4)\, d_F d_F n_f}_{\beta^6}=\beta^6 \, \frac{d_F^{abcd} d_F^{abcd}}{N_c} n_f \left(-\frac{904}{1225}-\frac{10132}{3675} \zeta_2+\frac{53248}{11025} \zeta_3-\frac{718}{735} \zeta_4-\frac{2816}{441} \zeta_5+\frac{38944}{11025} \, \zeta_2 \zeta_3 \right) \, ,
\label{dFdFb6}
\eeq
and they are used in Eq. (\ref{GammaA2}).

\mysection{Explicit analytical results for $\Gamma^{(4)}$}

The four-loop massive-QCD cusp anomalous dimension is given by Eq. (\ref{Gamma4}) in Section 3, with five of the color-structure terms given explicitly in that Section while the other four terms are written using terms $P$, $Q$, $M$, and $B$. Here, we present explicit expression for these terms that involve multiple polylogarithms of weight up to 7. 

We define $x=e^{-\theta}$, $\xi_{\theta}=\coth \theta$, and $\chi_{\theta}=1/\sinh \theta$. 
We also define iterated integrals, 
\beq
L_\varnothing=1, \qquad
L_{\lambda u}(x)=\int_1^x \omega_{\lambda}(t) \, L_u(t) \, dt .
\eeq
The forms we use are
\begin{align}
\omega_{\mathrm a}\, dx&=d\theta=-d\log x,\notag\\
\omega_{\mathrm b}\, dx&=\coth\theta\, d\theta
                 =d\log(1-x^2)-d\log x,\notag\\
\omega_{\mathrm c}\, dx&=\frac{d\theta}{\sinh\theta}
                 =d\log(1-x)-d\log(1+x),\notag\\
\omega_{\mathrm d}\, dx&=\tanh\theta\, d\theta
                 =d\log(1+x^2)-d\log x .
\end{align}

In the following expressions, the argument $x$ of all the functions is understood. 

\subsection{The term $P$}

We have
\beq
P=  p_{0} + \xi_\theta \, p_{1} + \xi_\theta^2 \, p_{2} + \xi_\theta^3 \, p_{3} + \xi_\theta^4 \, p_{4} + \chi_\theta \, p_{5} + \xi_\theta\chi_\theta \, p_{6}
\eeq
where
\begingroup\small\allowdisplaybreaks[3]
\begin{align*}
 p_{0}={}&\big(-\tfrac{2243}{2304}+\tfrac{2911}{648}\zeta_2-\tfrac{7421}{1728}\zeta_3-\tfrac{231}{80}\zeta_2^2+\tfrac{19}{16}\zeta_2\zeta_3+\tfrac{75}{32}\zeta_5+\tfrac{6}{5}\zeta_2^3\big)\\
 &\quad{}+\big(\tfrac{4067}{1296}-\tfrac{103}{48}\zeta_2+\tfrac{25}{24}\zeta_3+\tfrac{11}{10}\zeta_2^2\big)L_{\mathrm{aa}}+\big(-\tfrac{55}{24}+\tfrac{7}{8}\zeta_2\big)L_{\mathrm{aba}}\\
 &\quad{}+\big(\tfrac{25}{16}-\tfrac{25}{12}\zeta_2\big)L_{\mathrm{baa}}+\big(-\tfrac{35}{16}+2\zeta_2\big)L_{\mathrm{aaaa}}+\tfrac{1}{2}L_{\mathrm{abba}}-\tfrac{1}{4}L_{\mathrm{baba}}\\
 &\quad{}-\tfrac{1}{4}L_{\mathrm{bbaa}}+2L_{\mathrm{aaaba}}+\tfrac{15}{8}L_{\mathrm{abaaa}}-\tfrac{71}{12}L_{\mathrm{baaaa}}+3L_{\mathrm{aaaaaa}}\, ,\\[2pt]
 p_{1}={}&\big(\tfrac{42139}{20736}-\tfrac{347}{81}\zeta_2+\tfrac{2303}{432}\zeta_3+\tfrac{3007}{960}\zeta_2^2-\tfrac{27}{16}\zeta_2\zeta_3-\tfrac{235}{64}\zeta_5-\tfrac{6}{5}\zeta_2^3\big)L_{\mathrm{a}}\\
 &\quad{}+\big(-\tfrac{4067}{1296}+\tfrac{101}{48}\zeta_2-\tfrac{47}{48}\zeta_3-\tfrac{11}{10}\zeta_2^2\big)L_{\mathrm{ba}}\\
 &\quad{}+\big(-\tfrac{7577}{1296}+\tfrac{241}{24}\zeta_2-\tfrac{203}{48}\zeta_3-\tfrac{18}{5}\zeta_2^2\big)L_{\mathrm{aaa}}\\
 &\quad{}+\big(\tfrac{55}{24}-\tfrac{1}{12}\zeta_2-\tfrac{11}{16}\zeta_3\big)L_{\mathrm{bba}}+\tfrac{11}{16}\zeta_3L_{\mathrm{cca}}+\big(\tfrac{125}{12}-3\zeta_2\big)L_{\mathrm{aaba}}\\
 &\quad{}+\big(\tfrac{1}{4}-\tfrac{13}{6}\zeta_2\big)L_{\mathrm{abaa}}+\big(\tfrac{115}{16}-\tfrac{41}{6}\zeta_2\big)L_{\mathrm{baaa}}-\tfrac{1}{2}L_{\mathrm{bbba}}\\
 &\quad{}+\big(\tfrac{431}{24}-12\zeta_2\big)L_{\mathrm{aaaaa}}-\tfrac{7}{2}L_{\mathrm{aabba}}-\tfrac{7}{4}L_{\mathrm{ababa}}+\tfrac{1}{4}L_{\mathrm{abbaa}}\\
 &\quad{}-\tfrac{9}{4}L_{\mathrm{baaba}}-\tfrac{5}{4}L_{\mathrm{babaa}}-\tfrac{4}{3}L_{\mathrm{bbaaa}}-10L_{\mathrm{aaaaba}}-2L_{\mathrm{aaabaa}}\\
 &\quad{}-8L_{\mathrm{aabaaa}}-\tfrac{13}{3}L_{\mathrm{abaaaa}}-\tfrac{211}{12}L_{\mathrm{baaaaa}}+\tfrac{11}{12}L_{\mathrm{bbabaa}}-\tfrac{11}{12}L_{\mathrm{ccabaa}}\\
 &\quad{}-28L_{\mathrm{aaaaaaa}}\, ,\\[2pt]
 p_{2}={}&\big(\tfrac{1}{24}\zeta_2-\tfrac{17}{4}\zeta_3+\tfrac{241}{240}\zeta_2^2+\zeta_2\zeta_3+\tfrac{45}{16}\zeta_5\big)L_{\mathrm{aa}}\\
 &\quad{}+\big(\tfrac{347}{81}-\tfrac{35}{12}\zeta_2+\tfrac{29}{12}\zeta_3+\tfrac{3}{4}\zeta_2^2\big)L_{\mathrm{aba}}\\
 &\quad{}+\big(-\tfrac{35}{6}\zeta_2+\tfrac{5}{2}\zeta_3+\tfrac{5}{2}\zeta_2^2\big)L_{\mathrm{baa}}+\big(-5+\tfrac{35}{12}\zeta_2+5\zeta_3\big)L_{\mathrm{aaaa}}\\
 &\quad{}+\big(-\tfrac{61}{12}+\tfrac{13}{12}\zeta_2\big)L_{\mathrm{abba}}+\big(-\tfrac{61}{12}+2\zeta_2\big)L_{\mathrm{baba}}+4\zeta_2L_{\mathrm{bbaa}}\\
 &\quad{}+\big(-\tfrac{67}{6}+6\zeta_2\big)L_{\mathrm{aaaba}}+\big(1+6\zeta_2\big)L_{\mathrm{aabaa}}+\big(-\tfrac{17}{2}+\tfrac{9}{2}\zeta_2\big)L_{\mathrm{abaaa}}\\
 &\quad{}+\tfrac{3}{2}L_{\mathrm{abbba}}+\big(-\tfrac{29}{3}+10\zeta_2\big)L_{\mathrm{baaaa}}+2L_{\mathrm{babba}}+2L_{\mathrm{bbaba}}\\
 &\quad{}+\tfrac{107}{6}L_{\mathrm{aaaaaa}}+10L_{\mathrm{aaabba}}+7L_{\mathrm{aababa}}+6L_{\mathrm{abaaba}}+\tfrac{37}{12}L_{\mathrm{ababaa}}\\
 &\quad{}+\tfrac{61}{12}L_{\mathrm{abbaaa}}+10L_{\mathrm{baaaba}}+8L_{\mathrm{baabaa}}+9L_{\mathrm{babaaa}}+8L_{\mathrm{bbaaaa}}\\
 &\quad{}+20L_{\mathrm{aaaaaba}}+14L_{\mathrm{aaaabaa}}+18L_{\mathrm{aaabaaa}}+12L_{\mathrm{aabaaaa}}\\
 &\quad{}+\tfrac{25}{2}L_{\mathrm{abaaaaa}}+25L_{\mathrm{baaaaaa}}\, ,\\[2pt]
 p_{3}={}&-\tfrac{3}{20}\zeta_2^2L_{\mathrm{aaa}}-\tfrac{3}{2}\zeta_3L_{\mathrm{aaba}}-2\zeta_3L_{\mathrm{abaa}}-\tfrac{3}{2}\zeta_3L_{\mathrm{baaa}}\\
 &\quad{}+\big(\tfrac{67}{12}-\tfrac{3}{2}\zeta_2\big)L_{\mathrm{aaaaa}}+\big(\tfrac{67}{12}-2\zeta_2\big)L_{\mathrm{aabba}}+\big(\tfrac{67}{12}-2\zeta_2\big)L_{\mathrm{ababa}}\\
 &\quad{}-3\zeta_2L_{\mathrm{abbaa}}-3\zeta_2L_{\mathrm{baaba}}-3\zeta_2L_{\mathrm{babaa}}-6L_{\mathrm{aaaaba}}-10L_{\mathrm{aaabaa}}\\
 &\quad{}-6L_{\mathrm{aabaaa}}-3L_{\mathrm{aabbba}}-4L_{\mathrm{abaaaa}}-4L_{\mathrm{ababba}}-4L_{\mathrm{abbaba}}\\
 &\quad{}-3L_{\mathrm{baaaaa}}-3L_{\mathrm{baabba}}-3L_{\mathrm{bababa}}-\tfrac{31}{2}L_{\mathrm{aaaaaaa}}-10L_{\mathrm{aaaabba}}\\
 &\quad{}-7L_{\mathrm{aaababa}}-6L_{\mathrm{aabaaba}}-4L_{\mathrm{aababaa}}-6L_{\mathrm{aabbaaa}}-10L_{\mathrm{abaaaba}}\\
 &\quad{}-8L_{\mathrm{abaabaa}}-9L_{\mathrm{ababaaa}}-6L_{\mathrm{abbaaaa}}-10L_{\mathrm{baaaaba}}-12L_{\mathrm{baaabaa}}\\
 &\quad{}-10L_{\mathrm{baabaaa}}-6L_{\mathrm{babaaaa}}\, ,\\[2pt]
 p_{4}={}&6L_{\mathrm{aaaaaba}}+10L_{\mathrm{aaaabaa}}+6L_{\mathrm{aaabaaa}}+3L_{\mathrm{aaabbba}}+4L_{\mathrm{aabaaaa}}\\
 &\quad{}+4L_{\mathrm{aababba}}+4L_{\mathrm{aabbaba}}+3L_{\mathrm{abaaaaa}}+3L_{\mathrm{abaabba}}+3L_{\mathrm{abababa}}\, ,\\[2pt]
 p_{5}={}&\big(\tfrac{69}{64}\zeta_3-\tfrac{219}{320}\zeta_2^2-\tfrac{5}{64}\zeta_5\big)L_{\mathrm{ca}}+\big(-\tfrac{5}{8}\zeta_3-\tfrac{21}{80}\zeta_2^2\big)L_{\mathrm{bca}}\\
 &\quad{}+\big(\tfrac{3}{32}\zeta_3+\tfrac{21}{80}\zeta_2^2\big)L_{\mathrm{cba}}-\tfrac{9}{32}\zeta_3L_{\mathrm{bbca}}+\tfrac{9}{32}\zeta_3L_{\mathrm{bcba}}\\
 &\quad{}+\big(\tfrac{13}{16}\zeta_2+\tfrac{7}{16}\zeta_3\big)L_{\mathrm{caaa}}-\tfrac{9}{32}\zeta_3L_{\mathrm{cbba}}+\tfrac{9}{32}\zeta_3L_{\mathrm{ccca}}+\tfrac{3}{8}\zeta_2L_{\mathrm{bcaaa}}\\
 &\quad{}-\tfrac{3}{8}\zeta_2L_{\mathrm{caaba}}+\big(-\tfrac{23}{16}+\tfrac{5}{4}\zeta_2\big)L_{\mathrm{cabaa}}-\tfrac{3}{8}\zeta_2L_{\mathrm{cbaaa}}+\tfrac{5}{6}L_{\mathrm{bcabaa}}\\
 &\quad{}+\tfrac{53}{16}L_{\mathrm{caaaaa}}+\tfrac{1}{4}L_{\mathrm{cababa}}+\tfrac{1}{4}L_{\mathrm{cabbaa}}-\tfrac{1}{8}L_{\mathrm{cbabaa}}+\tfrac{3}{8}L_{\mathrm{bbcabaa}}\\
 &\quad{}+\tfrac{3}{2}L_{\mathrm{bcaaaaa}}-\tfrac{3}{8}L_{\mathrm{bcbabaa}}-\tfrac{1}{2}L_{\mathrm{caaabaa}}-\tfrac{3}{8}L_{\mathrm{caabaaa}}+\tfrac{17}{4}L_{\mathrm{cabaaaa}}\\
 &\quad{}-\tfrac{3}{2}L_{\mathrm{cbaaaaa}}+\tfrac{3}{8}L_{\mathrm{cbbabaa}}-\tfrac{3}{8}L_{\mathrm{cccabaa}}\, ,\\[2pt]
 p_{6}={}&\tfrac{1}{16}\zeta_2^2L_{\mathrm{aca}}+\tfrac{1}{8}\zeta_2^2L_{\mathrm{caa}}+\tfrac{3}{32}\zeta_3L_{\mathrm{abca}}+\tfrac{3}{32}\zeta_3L_{\mathrm{acba}}+\tfrac{3}{8}\zeta_3L_{\mathrm{caba}}\\
 &\quad{}+\tfrac{1}{8}\zeta_2L_{\mathrm{acaaa}}+\tfrac{1}{2}\zeta_2L_{\mathrm{caaaa}}-\tfrac{1}{8}L_{\mathrm{abcabaa}}-\tfrac{1}{4}L_{\mathrm{acaaaaa}}-\tfrac{1}{4}L_{\mathrm{acababa}}\\
 &\quad{}-\tfrac{1}{4}L_{\mathrm{acabbaa}}-\tfrac{1}{8}L_{\mathrm{acbabaa}}-\tfrac{1}{2}L_{\mathrm{caababa}}-\tfrac{1}{2}L_{\mathrm{caabbaa}}-\tfrac{3}{4}L_{\mathrm{cabaaba}}\\
 &\quad{}-\tfrac{5}{4}L_{\mathrm{cababaa}}-\tfrac{3}{4}L_{\mathrm{cabbaaa}}\, .
\end{align*}
\endgroup

\subsection{The term $Q$}

We have
\beq
Q=  q_{0} + \xi_\theta \, q_{1} + \xi_\theta^2 \, q_{2} + \xi_\theta^3 \, q_{3} + \xi_\theta^4 \, q_{4} + \chi_\theta \, q_{5} + \xi_\theta\chi_\theta \, q_{6} + \sinh\theta \, q_{7}
\eeq
where
\begingroup\small\allowdisplaybreaks[3]
\begin{align*}
 q_{0}={}&\big(\tfrac{113}{64}\zeta_2+\tfrac{241}{384}\zeta_3+\tfrac{89}{80}\zeta_2^2+\tfrac{653}{192}\zeta_2\zeta_3-\tfrac{13445}{1536}\zeta_5-\tfrac{3}{10}\zeta_2^3\big)\\
 &\quad{}+\big(\tfrac{125}{192}\zeta_2-\tfrac{807}{128}\zeta_3-\tfrac{3}{10}\zeta_2^2\big)L_{\mathrm{aa}}+\big(\tfrac{1}{96}+\tfrac{7}{32}\zeta_2-6\zeta_3\big)L_{\mathrm{aba}}\\
 &\quad{}+\tfrac{7}{16}\zeta_2L_{\mathrm{ada}}+\big(\tfrac{79}{48}-\tfrac{1931}{192}\zeta_2+8\zeta_3\big)L_{\mathrm{baa}}+\big(\tfrac{41}{12}-13\zeta_2\big)L_{\mathrm{aaaa}}\\
 &\quad{}+\big(-\tfrac{1}{96}+8\zeta_2\big)L_{\mathrm{baba}}+8\zeta_2L_{\mathrm{bada}}-\tfrac{5}{2}L_{\mathrm{bbaa}}+\tfrac{3}{16}L_{\mathrm{aaaba}}\\
 &\quad{}+\tfrac{395}{48}L_{\mathrm{aabaa}}+\tfrac{7}{32}L_{\mathrm{abaaa}}+\tfrac{7}{4}L_{\mathrm{adaaa}}-\tfrac{305}{12}L_{\mathrm{baaaa}}-\tfrac{413}{96}L_{\mathrm{bbaba}}\\
 &\quad{}-29L_{\mathrm{aaaaaa}}+8L_{\mathrm{ababaa}}-16L_{\mathrm{baabaa}}+8L_{\mathrm{babaaa}}+32L_{\mathrm{badaaa}}\, ,\\[2pt]
 q_{1}={}&\big(-\tfrac{13}{192}\zeta_2-\tfrac{13}{384}\zeta_3-\tfrac{731}{192}\zeta_2\zeta_3+\tfrac{8315}{1536}\zeta_5+\tfrac{3}{10}\zeta_2^3\big)L_{\mathrm{a}}\\
 &\quad{}+\big(-\tfrac{19}{96}\zeta_2+\tfrac{13}{2}\zeta_3+\tfrac{1}{2}\zeta_2^2\big)L_{\mathrm{ba}}-\tfrac{7}{16}\zeta_2L_{\mathrm{da}}\\
 &\quad{}+\big(-\tfrac{53}{32}+\tfrac{61}{6}\zeta_2-\tfrac{39}{128}\zeta_3+\tfrac{9}{10}\zeta_2^2\big)L_{\mathrm{aaa}}+\tfrac{1}{4}\zeta_3L_{\mathrm{bba}}-\tfrac{1}{4}\zeta_3L_{\mathrm{cca}}\\
 &\quad{}+\big(-\tfrac{1}{48}-\tfrac{193}{32}\zeta_2\big)L_{\mathrm{aaba}}-\tfrac{97}{16}\zeta_2L_{\mathrm{aada}}+\big(\tfrac{41}{16}+\tfrac{2213}{192}\zeta_2\big)L_{\mathrm{abaa}}\\
 &\quad{}+\big(-\tfrac{163}{96}-\tfrac{41}{12}\zeta_2\big)L_{\mathrm{baaa}}-\tfrac{7}{4}L_{\mathrm{daaa}}+\big(\tfrac{77}{3}+3\zeta_2\big)L_{\mathrm{aaaaa}}\\
 &\quad{}+\tfrac{13}{3}L_{\mathrm{ababa}}-\tfrac{23}{3}L_{\mathrm{babaa}}+3L_{\mathrm{bbaaa}}-\tfrac{17}{16}L_{\mathrm{aaaaba}}+\tfrac{307}{48}L_{\mathrm{aaabaa}}\\
 &\quad{}-\tfrac{97}{32}L_{\mathrm{aabaaa}}-\tfrac{97}{4}L_{\mathrm{aadaaa}}+\tfrac{299}{12}L_{\mathrm{abaaaa}}+\tfrac{179}{96}L_{\mathrm{abbaba}}\\
 &\quad{}-\tfrac{32}{3}L_{\mathrm{baaaaa}}-\tfrac{5}{6}L_{\mathrm{bababa}}+2L_{\mathrm{babbaa}}-\tfrac{1}{3}L_{\mathrm{bbabaa}}+\tfrac{1}{3}L_{\mathrm{ccabaa}}\\
 &\quad{}+7L_{\mathrm{aaaaaaa}}\, ,\\[2pt]
 q_{2}={}&\big(-\tfrac{1}{4}\zeta_3-\tfrac{1}{5}\zeta_2^2+\tfrac{3}{2}\zeta_2\zeta_3-\tfrac{5}{2}\zeta_5\big)L_{\mathrm{aa}}-\tfrac{1}{4}\zeta_2L_{\mathrm{aba}}-\tfrac{1}{2}\zeta_2L_{\mathrm{ada}}\\
 &\quad{}+\big(\zeta_3-\tfrac{3}{5}\zeta_2^2\big)L_{\mathrm{baa}}+\big(5\zeta_2+6\zeta_3\big)L_{\mathrm{aaaa}}-3\zeta_3L_{\mathrm{abba}}+3\zeta_3L_{\mathrm{acca}}\\
 &\quad{}+\big(-5\zeta_2+6\zeta_3\big)L_{\mathrm{baba}}-6\zeta_2L_{\mathrm{bada}}-8\zeta_3L_{\mathrm{bbaa}}\\
 &\quad{}+\big(-\tfrac{1}{4}+3\zeta_2\big)L_{\mathrm{aaaba}}+\big(-\tfrac{1}{2}-5\zeta_2\big)L_{\mathrm{aabaa}}\\
 &\quad{}+\big(-\tfrac{13}{4}-5\zeta_2\big)L_{\mathrm{abaaa}}-2L_{\mathrm{adaaa}}+10\zeta_2L_{\mathrm{baaaa}}-8\zeta_2L_{\mathrm{bbaba}}\\
 &\quad{}-8\zeta_2L_{\mathrm{bbada}}+15L_{\mathrm{aaaaaa}}-L_{\mathrm{aababa}}-2L_{\mathrm{aabbaa}}+2L_{\mathrm{abaaba}}\\
 &\quad{}-6L_{\mathrm{abbaaa}}+9L_{\mathrm{baaaba}}+10L_{\mathrm{baabaa}}-11L_{\mathrm{babaaa}}-24L_{\mathrm{badaaa}}\\
 &\quad{}+10L_{\mathrm{aaaaaba}}+4L_{\mathrm{aaaabaa}}-12L_{\mathrm{aaabaaa}}-10L_{\mathrm{aabaaaa}}-10L_{\mathrm{abaaaaa}}\\
 &\quad{}+4L_{\mathrm{abbabaa}}-4L_{\mathrm{accabaa}}+22L_{\mathrm{baaaaaa}}-8L_{\mathrm{bababaa}}+16L_{\mathrm{bbaabaa}}\\
 &\quad{}-8L_{\mathrm{bbabaaa}}-32L_{\mathrm{bbadaaa}}\, ,\\[2pt]
 q_{3}={}&\big(-3\zeta_3-\tfrac{3}{10}\zeta_2^2\big)L_{\mathrm{aaa}}+3\zeta_2L_{\mathrm{aaba}}+4\zeta_2L_{\mathrm{aada}}-\zeta_3L_{\mathrm{abaa}}-3\zeta_3L_{\mathrm{baaa}}\\
 &\quad{}-3\zeta_2L_{\mathrm{aaaaa}}+2\zeta_2L_{\mathrm{ababa}}+4\zeta_2L_{\mathrm{abada}}+6\zeta_2L_{\mathrm{baaba}}+8\zeta_2L_{\mathrm{baada}}\\
 &\quad{}-10L_{\mathrm{aaaaba}}-8L_{\mathrm{aaabaa}}+12L_{\mathrm{aabaaa}}+16L_{\mathrm{aadaaa}}-9L_{\mathrm{aaaaaaa}}\\
 &\quad{}-2L_{\mathrm{aabaaba}}+6L_{\mathrm{aabbaaa}}-6L_{\mathrm{abaaaba}}-6L_{\mathrm{abaabaa}}+8L_{\mathrm{ababaaa}}\\
 &\quad{}+16L_{\mathrm{abadaaa}}-12L_{\mathrm{baaaaba}}-18L_{\mathrm{baaabaa}}+18L_{\mathrm{baabaaa}}+32L_{\mathrm{baadaaa}}\, ,\\[2pt]
 q_{4}={}&3\zeta_3L_{\mathrm{aaaa}}-3\zeta_2L_{\mathrm{aaaba}}-4\zeta_2L_{\mathrm{aaada}}+10L_{\mathrm{aaaaaba}}+8L_{\mathrm{aaaabaa}}\\
 &\quad{}-12L_{\mathrm{aaabaaa}}-16L_{\mathrm{aaadaaa}}\, ,\\[2pt]
 q_{5}={}&\big(-\tfrac{227}{32}\zeta_3-\tfrac{123}{80}\zeta_2^2-\tfrac{11}{32}\zeta_2\zeta_3+\tfrac{1175}{256}\zeta_5\big)L_{\mathrm{ca}}+\big(-\tfrac{3}{16}\zeta_3-\tfrac{1}{8}\zeta_2^2\big)L_{\mathrm{bca}}\\
 &\quad{}+\big(\tfrac{15}{16}\zeta_3+\tfrac{1}{8}\zeta_2^2\big)L_{\mathrm{cba}}+\tfrac{3}{8}\zeta_3L_{\mathrm{bbca}}-\tfrac{3}{8}\zeta_3L_{\mathrm{bcba}}\\
 &\quad{}+\big(-\tfrac{21}{16}\zeta_2-\tfrac{41}{64}\zeta_3\big)L_{\mathrm{caaa}}+\tfrac{3}{8}\zeta_3L_{\mathrm{cbba}}-\tfrac{3}{8}\zeta_3L_{\mathrm{ccca}}-\tfrac{11}{8}\zeta_2L_{\mathrm{bcaaa}}\\
 &\quad{}-\tfrac{59}{16}\zeta_2L_{\mathrm{caaba}}-\tfrac{31}{8}\zeta_2L_{\mathrm{caada}}+\big(\tfrac{227}{24}+\tfrac{177}{32}\zeta_2\big)L_{\mathrm{cabaa}}+\tfrac{11}{8}\zeta_2L_{\mathrm{cbaaa}}\\
 &\quad{}+\tfrac{1}{4}L_{\mathrm{bcabaa}}-\tfrac{3}{4}L_{\mathrm{caaaaa}}+\tfrac{17}{4}L_{\mathrm{cababa}}+\tfrac{3}{2}L_{\mathrm{cabbaa}}-\tfrac{5}{4}L_{\mathrm{cbabaa}}\\
 &\quad{}-\tfrac{1}{2}L_{\mathrm{bbcabaa}}-\tfrac{5}{2}L_{\mathrm{bcaaaaa}}+\tfrac{3}{2}L_{\mathrm{bcababa}}+L_{\mathrm{bcabbaa}}+\tfrac{1}{2}L_{\mathrm{bcbabaa}}\\
 &\quad{}-\tfrac{9}{8}L_{\mathrm{caaaaba}}+\tfrac{19}{8}L_{\mathrm{caaabaa}}-\tfrac{59}{16}L_{\mathrm{caabaaa}}-\tfrac{31}{2}L_{\mathrm{caadaaa}}\\
 &\quad{}+\tfrac{29}{2}L_{\mathrm{cabaaaa}}+\tfrac{39}{16}L_{\mathrm{cabbaba}}+\tfrac{5}{2}L_{\mathrm{cbaaaaa}}-\tfrac{3}{2}L_{\mathrm{cbababa}}-L_{\mathrm{cbabbaa}}\\
 &\quad{}-\tfrac{1}{2}L_{\mathrm{cbbabaa}}+\tfrac{1}{2}L_{\mathrm{cccabaa}}\, ,\\[2pt]
 q_{6}={}&\tfrac{9}{40}\zeta_2^2L_{\mathrm{aca}}+\tfrac{9}{20}\zeta_2^2L_{\mathrm{caa}}-\tfrac{3}{8}\zeta_3L_{\mathrm{abca}}-\tfrac{3}{8}\zeta_3L_{\mathrm{acba}}-\tfrac{3}{2}\zeta_3L_{\mathrm{caba}}\\
 &\quad{}+\tfrac{3}{8}\zeta_2L_{\mathrm{acaaa}}+\tfrac{3}{2}\zeta_2L_{\mathrm{caaaa}}+\tfrac{1}{2}L_{\mathrm{abcabaa}}+\tfrac{3}{2}L_{\mathrm{acaaaaa}}-\tfrac{1}{2}L_{\mathrm{acababa}}\\
 &\quad{}+\tfrac{1}{2}L_{\mathrm{acbabaa}}+\tfrac{9}{2}L_{\mathrm{caaaaaa}}-L_{\mathrm{caababa}}-L_{\mathrm{cabaaba}}+L_{\mathrm{cababaa}}\, ,\\[2pt]
 q_{7}={}&\big(-\tfrac{1}{64}\zeta_2\zeta_3+\tfrac{25}{512}\zeta_5\big)L_{\mathrm{ca}}-\tfrac{7}{128}\zeta_3L_{\mathrm{caaa}}-\tfrac{1}{32}\zeta_2L_{\mathrm{caaba}}-\tfrac{1}{16}\zeta_2L_{\mathrm{caada}}\\
 &\quad{}+\tfrac{7}{64}\zeta_2L_{\mathrm{cabaa}}-\tfrac{1}{16}L_{\mathrm{caaaaba}}+\tfrac{1}{16}L_{\mathrm{caaabaa}}-\tfrac{1}{32}L_{\mathrm{caabaaa}}\\
 &\quad{}-\tfrac{1}{4}L_{\mathrm{caadaaa}}+\tfrac{1}{4}L_{\mathrm{cabaaaa}}+\tfrac{1}{32}L_{\mathrm{cabbaba}}\, .
\end{align*}
\endgroup

\subsection{The term $M$}

We have
\beq
M=  m_{0} + \xi_\theta \, m_{1} + \xi_\theta^2 \, m_{2} + \xi_\theta^3 \, m_{3} + \chi_\theta \, m_{4}
\eeq
where
\begingroup\small\allowdisplaybreaks[3]
\begin{align*}
 m_{0}={}&\big(\tfrac{7277}{13824}-\tfrac{6133}{5184}\zeta_2+\tfrac{4963}{3456}\zeta_3+\tfrac{163}{480}\zeta_2^2-\tfrac{5}{16}\zeta_2\zeta_3-\tfrac{5}{16}\zeta_5\big)\\
 &\quad{}+\big(-\tfrac{5593}{5184}+\tfrac{11}{24}\zeta_2-\tfrac{7}{24}\zeta_3\big)L_{\mathrm{aa}}+\tfrac{5}{12}L_{\mathrm{aba}}+\big(-\tfrac{1}{8}+\tfrac{1}{12}\zeta_2\big)L_{\mathrm{baa}}\\
 &\quad{}+\tfrac{1}{2}L_{\mathrm{aaaa}}+\tfrac{5}{12}L_{\mathrm{baaaa}}\, ,\\[2pt]
 m_{1}={}&\big(-\tfrac{39883}{41472}+\tfrac{6673}{5184}\zeta_2-\tfrac{6223}{3456}\zeta_3-\tfrac{67}{160}\zeta_2^2+\tfrac{3}{8}\zeta_2\zeta_3+\tfrac{15}{32}\zeta_5\big)L_{\mathrm{a}}\\
 &\quad{}+\big(\tfrac{5593}{5184}-\tfrac{5}{12}\zeta_2+\tfrac{7}{24}\zeta_3\big)L_{\mathrm{ba}}+\big(\tfrac{7321}{5184}-\tfrac{7}{6}\zeta_2+\tfrac{7}{24}\zeta_3\big)L_{\mathrm{aaa}}\\
 &\quad{}+\big(-\tfrac{5}{12}-\tfrac{1}{6}\zeta_2+\tfrac{1}{8}\zeta_3\big)L_{\mathrm{bba}}-\tfrac{1}{8}\zeta_3L_{\mathrm{cca}}-\tfrac{5}{3}L_{\mathrm{aaba}}-\tfrac{1}{3}\zeta_2L_{\mathrm{abaa}}\\
 &\quad{}+\big(-\tfrac{5}{4}+\tfrac{1}{3}\zeta_2\big)L_{\mathrm{baaa}}-\tfrac{7}{3}L_{\mathrm{aaaaa}}-\tfrac{1}{6}L_{\mathrm{bbaaa}}-\tfrac{2}{3}L_{\mathrm{abaaaa}}\\
 &\quad{}+\tfrac{5}{6}L_{\mathrm{baaaaa}}-\tfrac{1}{6}L_{\mathrm{bbabaa}}+\tfrac{1}{6}L_{\mathrm{ccabaa}}\, ,\\[2pt]
 m_{2}={}&\big(-\tfrac{1}{24}\zeta_2+\tfrac{5}{8}\zeta_3-\tfrac{11}{120}\zeta_2^2\big)L_{\mathrm{aa}}+\big(-\tfrac{6673}{5184}+\tfrac{5}{12}\zeta_2-\tfrac{5}{12}\zeta_3\big)L_{\mathrm{aba}}\\
 &\quad{}+\tfrac{5}{6}\zeta_2L_{\mathrm{baa}}+\big(\tfrac{3}{4}-\tfrac{1}{6}\zeta_2\big)L_{\mathrm{aaaa}}+\big(\tfrac{5}{6}+\tfrac{1}{6}\zeta_2\big)L_{\mathrm{abba}}+\tfrac{5}{6}L_{\mathrm{baba}}\\
 &\quad{}+\tfrac{5}{3}L_{\mathrm{aaaba}}+\tfrac{5}{4}L_{\mathrm{abaaa}}+\tfrac{5}{3}L_{\mathrm{baaaa}}-\tfrac{1}{3}L_{\mathrm{aaaaaa}}+\tfrac{1}{6}L_{\mathrm{ababaa}}\\
 &\quad{}+\tfrac{1}{6}L_{\mathrm{abbaaa}}\, ,\\[2pt]
 m_{3}={}&-\tfrac{5}{6}L_{\mathrm{aaaaa}}-\tfrac{5}{6}L_{\mathrm{aabba}}-\tfrac{5}{6}L_{\mathrm{ababa}}\, ,\\[2pt]
 m_{4}={}&\big(-\tfrac{3}{32}\zeta_3+\tfrac{1}{8}\zeta_2^2-\tfrac{1}{16}\zeta_2\zeta_3-\tfrac{5}{32}\zeta_5\big)L_{\mathrm{ca}}+\big(\tfrac{7}{64}\zeta_3+\tfrac{7}{160}\zeta_2^2\big)L_{\mathrm{bca}}\\
 &\quad{}+\big(-\tfrac{3}{64}\zeta_3-\tfrac{7}{160}\zeta_2^2\big)L_{\mathrm{cba}}+\tfrac{3}{64}\zeta_3L_{\mathrm{bbca}}-\tfrac{3}{64}\zeta_3L_{\mathrm{bcba}}\\
 &\quad{}+\big(-\tfrac{3}{16}\zeta_2-\tfrac{7}{32}\zeta_3\big)L_{\mathrm{caaa}}+\tfrac{3}{64}\zeta_3L_{\mathrm{cbba}}-\tfrac{3}{64}\zeta_3L_{\mathrm{ccca}}\\
 &\quad{}-\tfrac{1}{16}\zeta_2L_{\mathrm{bcaaa}}+\tfrac{1}{16}\zeta_2L_{\mathrm{caaba}}+\big(\tfrac{1}{8}-\tfrac{1}{8}\zeta_2\big)L_{\mathrm{cabaa}}+\tfrac{1}{16}\zeta_2L_{\mathrm{cbaaa}}\\
 &\quad{}-\tfrac{7}{48}L_{\mathrm{bcabaa}}-\tfrac{5}{8}L_{\mathrm{caaaaa}}+\tfrac{1}{16}L_{\mathrm{cbabaa}}-\tfrac{1}{16}L_{\mathrm{bbcabaa}}-\tfrac{1}{4}L_{\mathrm{bcaaaaa}}\\
 &\quad{}+\tfrac{1}{16}L_{\mathrm{bcbabaa}}+\tfrac{1}{4}L_{\mathrm{caaabaa}}+\tfrac{1}{16}L_{\mathrm{caabaaa}}-\tfrac{1}{2}L_{\mathrm{cabaaaa}}\\
 &\quad{}+\tfrac{1}{4}L_{\mathrm{cbaaaaa}}-\tfrac{1}{16}L_{\mathrm{cbbabaa}}+\tfrac{1}{16}L_{\mathrm{cccabaa}}\, .
\end{align*}
\endgroup

\subsection{The term $B$}

We have
\beq
B=  b_{0} + \xi_\theta \, b_{1} + \chi_\theta \, b_{2} + \sinh\theta \, b_{3}
\eeq
where
\begingroup\small\allowdisplaybreaks[3]
\begin{align*}
 b_{0}={}&\big(-\tfrac{143}{4608}+\tfrac{45}{64}\zeta_2-\tfrac{41}{48}\zeta_3-\tfrac{27}{16}\zeta_2^2-\tfrac{77}{64}\zeta_2\zeta_3+\tfrac{2605}{512}\zeta_5\big)\\
 &\quad{}+\big(\tfrac{67}{64}\zeta_2+\tfrac{213}{128}\zeta_3\big)L_{\mathrm{aa}}+\big(-\tfrac{1}{32}+\tfrac{3}{32}\zeta_2\big)L_{\mathrm{aba}}+\tfrac{3}{16}\zeta_2L_{\mathrm{ada}}\\
 &\quad{}+\big(\tfrac{17}{16}+\tfrac{11}{64}\zeta_2\big)L_{\mathrm{baa}}+\tfrac{7}{4}L_{\mathrm{aaaa}}+\tfrac{1}{32}L_{\mathrm{baba}}+\tfrac{3}{16}L_{\mathrm{aaaba}}\\
 &\quad{}-\tfrac{35}{16}L_{\mathrm{aabaa}}+\tfrac{3}{32}L_{\mathrm{abaaa}}+\tfrac{3}{4}L_{\mathrm{adaaa}}+\tfrac{17}{4}L_{\mathrm{baaaa}}+\tfrac{77}{32}L_{\mathrm{bbaba}}\, ,\\[2pt]
 b_{1}={}&\big(\tfrac{143}{4608}+\tfrac{13}{64}\zeta_2+\tfrac{19}{96}\zeta_3+\tfrac{83}{64}\zeta_2\zeta_3-\tfrac{955}{512}\zeta_5\big)L_{\mathrm{a}}+\big(-\tfrac{29}{32}\zeta_2-\tfrac{3}{2}\zeta_3\big)L_{\mathrm{ba}}\\
 &\quad{}-\tfrac{3}{16}\zeta_2L_{\mathrm{da}}+\big(-\tfrac{33}{32}-\tfrac{1}{2}\zeta_2-\tfrac{171}{128}\zeta_3\big)L_{\mathrm{aaa}}+\tfrac{3}{2}\zeta_3L_{\mathrm{bba}}-\tfrac{3}{2}\zeta_3L_{\mathrm{cca}}\\
 &\quad{}+\big(\tfrac{1}{16}+\tfrac{3}{32}\zeta_2\big)L_{\mathrm{aaba}}+\tfrac{3}{16}\zeta_2L_{\mathrm{aada}}+\big(-\tfrac{3}{16}-\tfrac{245}{64}\zeta_2\big)L_{\mathrm{abaa}}\\
 &\quad{}+\big(-\tfrac{29}{32}+\tfrac{7}{2}\zeta_2\big)L_{\mathrm{baaa}}-\tfrac{3}{4}L_{\mathrm{daaa}}-5L_{\mathrm{aaaaa}}-\tfrac{5}{2}L_{\mathrm{ababa}}+2L_{\mathrm{babaa}}\\
 &\quad{}+\tfrac{3}{16}L_{\mathrm{aaaaba}}+\tfrac{29}{16}L_{\mathrm{aaabaa}}+\tfrac{3}{32}L_{\mathrm{aabaaa}}+\tfrac{3}{4}L_{\mathrm{aadaaa}}-\tfrac{35}{4}L_{\mathrm{abaaaa}}\\
 &\quad{}-\tfrac{35}{32}L_{\mathrm{abbaba}}+8L_{\mathrm{baaaaa}}+L_{\mathrm{bababa}}-2L_{\mathrm{bbabaa}}+2L_{\mathrm{ccabaa}}\, ,\\[2pt]
 b_{2}={}&\big(\tfrac{69}{32}\zeta_3+\tfrac{27}{16}\zeta_2^2-\tfrac{3}{32}\zeta_2\zeta_3-\tfrac{825}{256}\zeta_5\big)L_{\mathrm{ca}}+\big(\tfrac{27}{16}\zeta_3+\tfrac{9}{16}\zeta_2^2\big)L_{\mathrm{bca}}\\
 &\quad{}+\big(-\tfrac{27}{16}\zeta_3-\tfrac{9}{16}\zeta_2^2\big)L_{\mathrm{cba}}+\tfrac{9}{16}\zeta_3L_{\mathrm{bbca}}-\tfrac{9}{16}\zeta_3L_{\mathrm{bcba}}\\
 &\quad{}+\big(-\tfrac{27}{16}\zeta_2-\tfrac{93}{64}\zeta_3\big)L_{\mathrm{caaa}}+\tfrac{9}{16}\zeta_3L_{\mathrm{cbba}}-\tfrac{9}{16}\zeta_3L_{\mathrm{ccca}}\\
 &\quad{}-\tfrac{9}{16}\zeta_2L_{\mathrm{bcaaa}}+\tfrac{15}{16}\zeta_2L_{\mathrm{caaba}}+\tfrac{9}{8}\zeta_2L_{\mathrm{caada}}\\
 &\quad{}+\big(-\tfrac{23}{8}-\tfrac{99}{32}\zeta_2\big)L_{\mathrm{cabaa}}+\tfrac{9}{16}\zeta_2L_{\mathrm{cbaaa}}-\tfrac{9}{4}L_{\mathrm{bcabaa}}-\tfrac{27}{4}L_{\mathrm{caaaaa}}\\
 &\quad{}-\tfrac{9}{4}L_{\mathrm{cababa}}+\tfrac{9}{4}L_{\mathrm{cbabaa}}-\tfrac{3}{4}L_{\mathrm{bbcabaa}}-\tfrac{9}{4}L_{\mathrm{bcaaaaa}}-\tfrac{3}{4}L_{\mathrm{bcababa}}\\
 &\quad{}+\tfrac{3}{4}L_{\mathrm{bcbabaa}}+\tfrac{3}{4}L_{\mathrm{caaaaba}}+\tfrac{15}{8}L_{\mathrm{caaabaa}}+\tfrac{15}{16}L_{\mathrm{caabaaa}}\\
 &\quad{}+\tfrac{9}{2}L_{\mathrm{caadaaa}}-9L_{\mathrm{cabaaaa}}-\tfrac{21}{16}L_{\mathrm{cabbaba}}+\tfrac{9}{4}L_{\mathrm{cbaaaaa}}+\tfrac{3}{4}L_{\mathrm{cbababa}}\\
 &\quad{}-\tfrac{3}{4}L_{\mathrm{cbbabaa}}+\tfrac{3}{4}L_{\mathrm{cccabaa}}\, ,\\[2pt]
 b_{3}={}&\big(\tfrac{3}{64}\zeta_2\zeta_3-\tfrac{75}{512}\zeta_5\big)L_{\mathrm{ca}}+\tfrac{21}{128}\zeta_3L_{\mathrm{caaa}}+\tfrac{3}{32}\zeta_2L_{\mathrm{caaba}}+\tfrac{3}{16}\zeta_2L_{\mathrm{caada}}\\
 &\quad{}-\tfrac{21}{64}\zeta_2L_{\mathrm{cabaa}}+\tfrac{3}{16}L_{\mathrm{caaaaba}}-\tfrac{3}{16}L_{\mathrm{caaabaa}}+\tfrac{3}{32}L_{\mathrm{caabaaa}}\\
 &\quad{}+\tfrac{3}{4}L_{\mathrm{caadaaa}}-\tfrac{3}{4}L_{\mathrm{cabaaaa}}-\tfrac{3}{32}L_{\mathrm{cabbaba}}\, .
\end{align*}
\endgroup

\end{document}